\documentclass[11pt,letterpaper]{article}
\usepackage[T1]{fontenc}
\usepackage{lmodern,microtype,amsmath,amssymb,amsthm,mathtools}
\usepackage[letterpaper,textwidth=6.15in,textheight=8.95in,top=.98in,footskip=29pt]{geometry}
\usepackage{xcolor}
\definecolor{links}{rgb}{.07,.19,.32}
\usepackage[colorlinks=true,linkcolor=links,citecolor=links,urlcolor=links,bookmarksnumbered=true,
pdfauthor={Kai Xu},
pdfsubject={Four-dimensional supersymmetry, chiral operators and the spectral gap},
pdftitle={The Chiral Ring and the Mass Gap in Four-Dimensional Super Yang-Mills Theory}]{hyperref}
\usepackage{bookmark}
\allowdisplaybreaks[2]
\numberwithin{equation}{section}
\newcommand{\bQ}{\overline Q}
\newcommand{\cH}{\mathcal H}
\newcommand{\cV}{\mathcal V}
\newcommand{\cO}{\mathcal O}

\newcommand{\cR}{\mathcal R}

\newcommand{\eps}{\epsilon}
\newcommand{\dd}{\mathrm d}
\newcommand{\id}{\mathbf 1}
\newcommand{\R}{\mathbb R}
\newcommand{\C}{\mathbb C}
\newcommand{\Z}{\mathbb Z}
\newcommand{\gC}{\mathfrak g_{\C}}
\newcommand{\vev}[1]{\langle #1\rangle}

\newcommand{\norm}[1]{\lVert#1\rVert}
\newcommand{\ce}[1]{\norm{#1}_E}
\newcommand{\fp}{\operatorname{FP}}
\newcommand{\tr}{\operatorname{tr}}
\newcommand{\im}{\operatorname{im}}
\newcommand{\arx}[1]{\href{https://arxiv.org/abs/#1}{\texttt{#1}}}
\newcommand{\Dinf}{\mathcal D_\infty}
\begin{document}
\begin{center}
\vspace*{.04in}
{\LARGE\bfseries The Chiral Ring and the Mass Gap in\\[5pt]
Four-Dimensional Super Yang--Mills Theory\par}
\vspace{.17in}
{\large Kai Xu\par}
\vspace{4pt}
{\small\itshape Yau Mathematical Sciences Center, Tsinghua University, Beijing, China\par}
\vspace{6pt}
{\small 13 December 2026, revised 17 December 2026\par}
\vspace{.13in}
\begin{minipage}{.91\textwidth}
\small
\noindent
In four-dimensional $\mathcal N=1$ super Yang--Mills theory, the
chiral ring determines the possible values of the gluino condensate.
Can this information about the vacuum exclude excitations of
arbitrarily low energy? We show how it can, assuming a continuum
theory with specified local operator identities and short-distance
bounds. Separating the factors in the chiral ring relation gives
a term linear in the supercurrent. Its coefficient at zero momentum
transfer is the derivative of the relation at the vacuum, and is
nonzero. Locality and supersymmetry then bound a derivative of
the stress tensor. We recover the translation generators from this
derivative and use their Ward identity to prove a spectral gap in
the entire vacuum sector. The construction of the theory is the
subject of a companion paper in preparation.

\smallskip
\noindent\emph{The text of this draft was written entirely by GPT.
I plan to rewrite the paper myself, giving a fuller account of the
physics and presenting more general results.}
\end{minipage}
\end{center}
\vspace{-.04in}

\section{Introduction}\label{intro}

How much can we learn about masses from correlation functions
that are constant? In pure $\mathcal N=1$ super Yang--Mills theory
let $S$ be the chiral gluino bilinear, proportional to
$\tr\lambda^\alpha\lambda_\alpha$. In a pure supersymmetric
vacuum, at distinct Euclidean points,
\begin{equation}\label{factor}
  \vev{S(x_1)\cdots S(x_j)}=\vev S^j .
\end{equation}
Ordinarily one extracts a mass from the decay of $\vev{S^\dagger(x)S(0)}$ instead.

There is a second exact statement. For a compact simple gauge
algebra of dual Coxeter number $h$, the chiral ring obeys
\cite{CDSW,Wring}
\begin{equation}\label{ring}
   f(S)=0,\qquad f(s)=s^h-\xi,\qquad \xi\ne0 .
\end{equation}
Here $\xi\propto\Lambda^{3h}$. For $SU(N)$, Cachazo, Douglas,
Seiberg and Witten \cite[eq.~(2.13)]{CDSW} obtained this relation
in studying the matrix model of Dijkgraaf and Vafa \cite{DV}.
After reduction on $T^2$, Hori and Vafa \cite[Sec.~8]{HV} found
an affine Toda mirror. Aganagic, Intriligator, Vafa and Warner
\cite[Sec.~7.1]{AIVW} identified $S$ with the hyperplane class
$x$ of $\mathbb{CP}^{N-1}$. The deformation $x^N=q_{\rm K}\ne0$
splits the classical $N$-fold root into $N$ simple roots.

What matters here is that $f'(v)=hv^{h-1}\ne0$ at $v=\vev S$.
If $S$ were the only light chiral field, a regular kinetic term
and a superpotential with derivative proportional to $f$ would
give it a mass. But how could we be sure we had included every
light field?

Every state of positive energy couples to the stress tensor.
Since $S$ occurs in the anomaly of the multiplet containing
that tensor, we can use (\ref{ring}) to study translations on
the entire vacuum Hilbert space.

\linespread{1.015}\selectfont
\subsection*{The argument}
\pdfbookmark[2]{The argument}{argument}

Suppose for a moment that there are states of arbitrarily small
positive energy. Look at the theory with energy resolution $E$,
or equivalently on distances of order $E^{-1}$. A translation
generator has the dimensions of energy. If it is obtained by
integrating a local field $D$ over a spacetime region of this
size, with a test function of order one, the natural size of $D$
is $E^5$. The argument has two parts.

First we use (\ref{ring}) to show that a particular derivative
$D$ of the stress tensor is smaller than this, by a factor tending
to zero with $E$. The crucial operation is to separate the $h$
factors of $S$ in space. The term with a single supercurrent
comes with coefficient $f'(v)$. All other terms contain additional
fluctuations, which we can estimate at large separation.

Next we recover the generator of translations from this very
$D$. Translating $D$ itself now gives a Ward identity with two
powers of $D$ on the right. Iterating the identity makes the
matrix elements of $D$ vanish identically below a
\emph{positive} energy. Translations then act trivially on
that whole interval. This last step excludes a continuous
spectrum down to zero, however small its weight in any given
two-point function.

\paragraph{Statement of the result.}
Let $\Omega$ be a pure supersymmetric vacuum on $\R^{3,1}$,
$\cH$ its cyclic Hilbert space of local physical states, and
$P_E=\id_{[0,E]}(H)$, with $H\Omega=0$. Under the local
hypotheses of Section~\ref{input} and
Appendices~\ref{uv}--\ref{estapp}, we obtain
\begin{equation}\label{goal}
                   P_m\cH=\C\Omega\qquad\text{for some }m>0 .
\end{equation}
The statement includes fermionic states. Other vacua belong to
different sectors. No assumption is made about the rate of
clustering at large distances.

\paragraph{Relation to the existence problem.}
As is customary in the physics of asymptotically free theories,
we take the continuum theory for granted here. A proof of
existence is the subject of a companion paper in preparation
\cite{companion}. The approach parallels the Wilson lattice
construction of pure Yang--Mills theory \cite{WilsonYM}.
In the supersymmetric theory one must also control the adjoint
Majorana field and tune its mass so as to recover supersymmetry.
Section~\ref{combine} specifies the results needed from the
construction. Once these results hold in the same continuum theory,
the two arguments together give a rigorous mathematical proof of
existence and a mass gap.

\paragraph{Earlier approaches.}
Witten's index \cite{W82,index} counts supersymmetric ground states
with signs. Excited pairs cancel however low their energy.
In the topological applications of Witten \cite{Wfour} and
Vafa and Witten \cite{VWdual}, a gap enters as an assumption.
Witten's point-splitting argument \cite[Sec.~5]{Wring} is a
closer precedent here. One can evaluate the coefficient $\xi$
of a local relation on a small circle. We need a representative
of that relation with the \emph{same} supercharge that moves the
separated insertions.

Seiberg and Witten \cite{SW} found monopole condensation after
a small adjoint mass deformation of $\mathcal N=2$ theory.
On a small circle monopole instantons generate the superpotential
\cite{KV,Vafa,DHKM,DHK} and, as \"Unsal showed \cite{Ushort,Ulong},
correlated pairs called bions generate the bosonic potential.
Atiyah and Witten \cite{AW} related the gap to the absence of
localized zero modes in smooth $G_2$ geometries, building on
Atiyah, Maldacena and Vafa \cite{AMV}. Maldacena and N\'u\~nez
\cite{MN} identified the difficulty of separating glueball and
Kaluza--Klein masses. Section~\ref{previouswork} discusses these
arguments and the role of holomorphic confinement \cite{BGK,BK}.

\section{The chiral ring, confinement and the spectrum}\label{previouswork}

Consider the connected correlator of $S^\dagger$ and $S$ at
Euclidean time separation $t$. With a fixed spatial smearing
and, if necessary, a small Euclidean time buffer, it has the form
\[
  \vev{\psi,e^{-tH}\psi}
     =\int_{(0,\infty)} e^{-tE}\,\dd\mu_\psi(E),
   \qquad \psi\perp\Omega .
\]
Here $\psi$ is made by the vacuum-subtracted insertion of $S$.
Even exact knowledge of a positive threshold in this measure
would leave open the possibility of lighter states orthogonal to
the states created by $S$. Equation~(\ref{goal}) asks for a common
threshold for the measures of \emph{all} vectors orthogonal
to $\Omega$ in a single sector.

\subsection{Vacuum counting and the index}

In a periodic spatial box Witten's index is
$\operatorname{Tr}(-1)^F e^{-\beta H}$ \cite{W82}.
For a simply connected simple group its absolute value on $T^3$
is $h$. Quantizing the component of flat connections with all three
holonomies in a maximal torus gives $\ell+1$ states, where $\ell$
is the rank. For $\operatorname{Spin}(7)$ this gives four instead
of five. Witten exhibited an isolated commuting triple outside
this component \cite[Appendix~I]{Wtorus}. In general, summing
over the connected components $X$ of the space of commuting
triples modulo conjugation gives \cite[eq.~(4.14)]{index}
\[
              \sum_X\bigl(1+\tfrac13\dim X\bigr)=h .
\]
For the flat connections see \cite{KRS,KSindex} and
\cite[Theorem~1.4.1]{BFM}. The extra states also have an
interpretation as twisted sectors of the orbifold obtained
on $T^2$ \cite[Sec.~7.1]{AIVW}.

Witten's refinement using a single supercharge is particularly
instructive \cite[eqs.~(3.7)--(3.12) and footnote~6]{index}.
The harmonic states for that charge lie in the kernel of
$H+\mathbf a\cdot\mathbf P$, for a unit vector $\mathbf a$.
In a box the momenta are discrete. A generic $\mathbf a$ avoids
every direction that would let a state of positive energy lie
in this kernel. Thus even this more detailed information about
the ground states is compatible with gaps tending to zero as
the volume grows.

\paragraph{Where a gap enters.}
On a K\"ahler surface with a nonzero holomorphic two-form,
Witten \cite[Secs.~2.3--2.5]{Wfour} perturbed the twisted
$\mathcal N=2$ theory while preserving a scalar supercharge.
Away from the zero divisor of the form, the remaining bulk
dynamics is that of pure $\mathcal N=1$ theory. Its assumed
gap permits a computation of Donaldson observables in terms
of separate vacua. Vafa and Witten \cite[Sec.~5]{VWdual}
used a related deformation in their test of $S$-duality in
twisted $\mathcal N=4$ theory. For $SU(2)$ the trivial embedding
leaves two expected confining vacua and the irreducible
embedding gives one Higgs vacuum. Donagi and Witten
\cite[Sec.~4.2]{DW} explained the general count. For $SU(N)$,
$d$ copies of a single irreducible $SU(2)$ representation of
dimension $N/d$ leave gauge algebra $\mathfrak{su}(d)$.
Inequivalent summands leave abelian photons. Assigning $d$
massive vacua to each of the former cases, including one for
$d=1$, gives $\sum_{d\mid N}d$. The pure-theory gap is an
input to this count.

\paragraph{A direct bound on correlations.}
Vafa and Witten also gave a direct decay argument in vector-like
gauge theories at $\theta=0$ \cite{VWpos}. Positivity of the
measure lets a bound on the smeared massive Dirac propagator in
each background pass to suitable flavor-charged correlators.
The flavor quantum numbers force a fermion line to span the
separation. A purely gluonic insertion need send no such line
across the interval, and the gluino here has zero Lagrangian
mass. Both features matter for a bound such as (\ref{goal}).

\subsection{From the condensate to an operator relation}

Novikov, Shifman, Vainshtein, Voloshin and Zakharov developed
the supersymmetric instanton calculus \cite{NSVZ,NSVVZ,NSVZi}.
The independence of position in (\ref{factor}) suggests a way
to calculate the condensate. Evaluate a chiral correlator at
short distance and then factorize at large distance
\cite{NSVZm,SV}.
Alternatively, one can add matter, compute in a weakly coupled
Higgs regime and decouple the matter. The superpotential of Affleck, Dine and
Seiberg \cite{ADS}, the Konishi anomaly \cite{Konishi} and
Seiberg's holomorphy arguments \cite{SeibergNR,ILS,SeibergVac}
explain why this is effective for chiral quantities.

The numerical coefficient of the condensate long posed a puzzle. The direct
strong-coupling instanton prescription and weak-coupling
decoupling gave different answers. In particular, Hollowood,
Khoze, Lee and Mattis \cite{HKLM} tested the factorization step
in higher instanton sectors and found a failure of clustering in
that prescription. For comparisons see \cite{DHKM,DHK,SVreview}. A proposed explanation
of the discrepancy invoked a chirally symmetric phase with zero
condensate \cite{KSh}. As stressed in \cite[eq.~(2.13)]{CDSW},
a state-independent relation (\ref{ring}) with $\xi\ne0$ excludes
such a supersymmetric clustering vacuum. We need no numerical
value for $\xi$.

The effective action of Veneziano and Yankielowicz \cite{VY}
reproduces the anomalies. Intriligator and Seiberg
\cite[eqs.~(4.10)--(4.13)]{IS} emphasized a limitation of
integrating in $S$. A Legendre transform gives the condensate
on each branch without telling us whether $S$ represents a
propagating particle. If we assume a single dynamical multiplet,
then locally $W'(S)\propto\log(S^h/\xi)$ and $W''(v)\propto h/v$.
The mass in the two-derivative approximation is
$|W''(v)|/g_{S\bar S}(v)$ and requires the kinetic metric.
Farrar, Gabadadze and Schwetz \cite{FGS} included operators
interpolating gluonic bound states and obtained two mixed
multiplets in their effective action.

Vafa and subsequently Cachazo, Intriligator and Vafa
\cite{Vlarge,CIV} expressed glueball superpotentials in terms of
periods by replacing wrapped branes with flux. Dijkgraaf and
Vafa \cite{DV,DVmatrix,DVgeom} related these quantities to a
matrix integral. For a breaking to $\prod_i U(N_i)$ their
infrared description takes the nonabelian factors to be
gapped. The planar free energy determines both the glueball
superpotential and the couplings of the surviving abelian
photons \cite[Secs.~2.1, 2.3]{DV}. Dijkgraaf, Grisaru, Lam,
Vafa and Zanon \cite{DGLVZ} derived the perturbative planar
rule in superspace. For adjoint matter, Cachazo, Douglas,
Seiberg and Witten \cite{CDSW} obtained the loop equation as
a generalized Konishi anomaly. Cachazo, Seiberg and Witten
\cite{CSW1,CSW2} followed the phases and their unbroken abelian
factors. In pure $SU(N)$ theory the key statement of
\cite[eq.~(2.13)]{CDSW} concerns local operators and can be
used in correlators with arbitrary insertions.

Classically the
invariant algebra of two odd adjoint variables modulo their
bracket relations is $\C[S]/(S^h)$. Cachazo, Douglas, Seiberg
and Witten treated $SU(N)$ and Witten treated $Sp$ and $SO$
\cite{CDSW,Wring}. Etingof and Kac treated $G_2$, Kumar proved
generation by $S$ uniformly, and Cederwall and Ferretti completed
the exceptional cases \cite{EK,Kumar,CF}. Quantum mechanically,
the scale $\Lambda^{3h}$ has the dimension and anomalous
spurion charge of $S^h$. Its nonzero coefficient splits the multiple root. The
torus calculation of Aganagic, Intriligator, Vafa and Warner
\cite[Sec.~7]{AIVW} makes the splitting particularly transparent.

For $SU(N)$ one must also distinguish two polynomials in the
same field. Matone and Mazzucato \cite[eqs.~(2),(4)]{MM}
discuss both the chiral relation and the proposed identity
$(S^N-\Lambda^{3N})^N=0$ before taking cohomology, in their
normalization. The polynomials $f$ and $f^N$ have the same
zeros, but $(f^N)'(v)=0$. Of these two relations, only the first gives
the linear term used in Section~\ref{separate}.

The order of operations matters. In Witten's one-instanton
calculation \cite[eqs.~(5.2)--(5.4)]{Wring} one can bring
$h-1$ factors together in $S(x)S^{h-1}(y)$. Setting $x=y$
before integrating over instanton moduli makes the zero-mode
integrand vanish. Taking $x\to y$ after integration gives a
nonzero result. Witten distinguishes this one-instanton number
from the coefficient in the full quantum theory. As the latter
multiplies the identity in a local relation, one can evaluate
it with convenient boundary conditions.

The ordinary chiral ring allows a sum
$\sum_{\dot\alpha}\bQ_{\dot\alpha}Y^{\dot\alpha}$.
For the displacement of the factors of $S$ we need
$\Phi_0-\xi\id=qY$ for one fixed $q$, with $\Phi_0$ the finite
part of a simultaneous collision. Both requirements enter
(\ref{descent})--(\ref{localrel}) and Appendix~\ref{uv}.

\subsection{Mass generation by deformation and compactification}

\paragraph{The adjoint mass.}
The reasoning of Seiberg and Witten
\cite[eqs.~(5.16)--(5.21)]{SW} goes in two directions.
In pure $\mathcal N=2$ $SU(2)$ theory, a small adjoint mass
could lift the scalar modulus at a regular point while leaving
a photon massless. The expected gap in the perturbed theory
therefore helped motivate the search for extra light charged
states. Conversely, given the light monopole at a singularity,
one can see the mass generation explicitly.
In terms of the dual coordinate $A_D$ and
the two charged chiral fields $M,\widetilde M$, the
$\mathcal N=1$ perturbation gives
\[
 W=\sqrt2 A_D M\widetilde M+\mu u(A_D),
 \qquad u=\vev{\tr\phi^2}.
\]
Since $u'(0)\ne0$, the vacuum at $A_D=0$ has
$M\widetilde M=-\mu u'(0)/\sqrt2$. The dual photon acquires
a Higgs mass. At the other singularity the light charged
particle is a dyon. With matter the light fields can change as the
adjoint mass varies \cite[Sec.~9]{SWmatter}. At higher rank
Douglas and Shenker \cite[eqs.~(2.19)--(2.21)]{DSrank}
distinguished the monopole condensates from vector masses,
which also depend on the dual couplings.
Cachazo and Vafa
\cite{CV} related extremization of a flux superpotential to
factorization of the Seiberg--Witten curve. Ferrari
\cite[Sec.~5.2]{Ferrari} addressed the mass gap directly.
He used the chiral expectation values in the deformed theory to
locate its vacua at the degenerations of the Seiberg--Witten
curve, and then invoked condensation in the low-energy theory.
This explains why precisely the points with light charged
particles enter the argument. Holomorphy protects chiral data such as the gluino condensate.
It supplies no lower bound on masses as one takes
$|\mu|\to\infty$ at fixed $\mathcal N=1$ scale to decouple
the adjoint chiral multiplet.

\paragraph{The monopole superpotential.}
Compactification introduces a second parameter, the circumference
$L$ of a spatial circle. Fermions are periodic. Polyakov's
three-dimensional mechanism \cite{Polyakov} and the
supersymmetric analysis of Affleck, Harvey and Witten \cite{AHW}
show why fermion zero modes matter. Seiberg and Witten
\cite[eq.~(3.37)]{SW3} and Aharony, Hanany, Intriligator,
Seiberg and Strassler \cite[eq.~(7.1)]{AHISS} obtained, up to
normalization, $W=Y^{-1}+\eta Y$ for the pure $SU(2)$ reduction.
Here $\eta$ is the four-dimensional instanton factor. At
$\eta\ne0$ the two critical points are $Y=\pm\eta^{-1/2}$.
Both run to infinity in the strict three-dimensional limit
at fixed three-dimensional coupling, where $\eta\to0$.

For $SU(N)$, Lee and Yi \cite{LY} described
the constituents of a periodic instanton. Lee \cite{Lee}
identified the role of the affine root for arbitrary simple groups. The constituent monopoles can be seen explicitly
in periodic instanton solutions \cite{LeeLu,KvB}. Geometrically, Witten's criterion
for a Euclidean five-brane to contribute to the superpotential
\cite{Wfive} underlies the construction of Katz and Vafa for
simply laced groups \cite{KV} and Vafa's extension to the
other simple algebras \cite{Vafa}. In gauge theory, Davies,
Hollowood, Khoze and Mattis \cite{DHKM} and Davies, Hollowood
and Khoze \cite{DHK} obtained the monopole terms and the
condensate. The affine Toda superpotential has $h$ critical
points. Appendix~\ref{circle} gives the calculation with the
dual Kac labels. See also the localization calculation of
Terashima \cite{Terashima}.

Vafa \cite[Sec.~2]{Vafa} pointed out that isolated critical
points are what one would expect from a four-dimensional gap.
For $SU(N)$ we can compare this observation directly with
(\ref{ring}). Write $X_i$ for logarithmic coordinates on the
Coulomb branch and $\eta=\exp(2\pi i\tau_{\rm YM})$ for the
instanton factor. Absorb a common prefactor in $W$ and use
the product constraint to eliminate the affine term. This gives
\[
 W=\sum_{i=1}^{N-1} e^{X_i}+\eta\,e^{-\sum_i X_i}.
\]
At a critical point all $N$ terms are equal to $s$, with
$s^N=\eta$. The Hessian is $s(\delta_{ij}+1)$ and has
determinant $Ns^{N-1}$, precisely the derivative of
$s^N-\eta$ in these coordinates. With a regular positive kinetic metric the critical
point therefore gives masses to all $N-1$ multiplets in this
description. The eigenvalues of this coordinate Hessian alone
do not give the masses. After canonical normalization the
leading semiclassical spectrum at fixed $N$, $NL\Lambda\ll1$,
is \cite[eq.~(6)]{CP}
\[
              m_p=M\sin^2(\pi p/N),\qquad 1\le p<N ,
\]
where $M$ is a common mass scale. Compare the dual-photon
calculation in \cite[Sec.~3.3.1]{Ulong}.

\paragraph{What gives the bosons a mass?}
Take $SU(2)$ with $L\Lambda\ll1$ at $\theta=0$. Write
$B=b-i\sigma$, where $b$ measures the departure of the holonomy
from its center-symmetric value and $\sigma$ is the dual photon
of period $2\pi$. At the center-symmetric holonomy the
ordinary and Kaluza--Klein monopoles have magnetic and
topological charges $(1,\tfrac12)$ and $(-1,\tfrac12)$,
respectively. Each carries two gluino zero modes
\cite[Sec.~3]{DHK}, \cite[Appendix~B]{PUindex}. A single event gives a fermion bilinear and
contributes to $W$, but the two unsaturated modes forbid a
purely bosonic potential at that order. With $S_0=4\pi^2/g^2(1/L)$
the leading terms are \cite[eqs.~(2.12)--(2.17)]{PSU}
\begin{align*}
 W &= A e^{-S_0}(e^{-B}+e^B),\\
 V &= g^{B\bar B}|\partial_B W|^2
    =2g^{B\bar B}|A|^2 e^{-2S_0}
         \bigl(\cosh 2b-\cos 2\sigma\bigr).
\end{align*}
Here $A$ includes the dimensional prefactor and $g^{B\bar B}$
is the inverse K\"ahler metric. The two minima in a period are
at $b=0$, $\sigma=0,\pi$. Both curvatures are positive.
The bosonic \emph{mass squared} starts at order $e^{-2S_0}$,
consistent with a fermion \emph{mass} of order $e^{-S_0}$
and equal masses in a supermultiplet.

\"Unsal \cite{Ushort,Ulong} identified the events represented
by these terms. At the symmetric point, a monopole of one
type paired with an antimonopole of the other has charges
$(\pm2,0)$.
Fermion exchange saturates the zero modes, leaving a bosonic
amplitude, and binds the pair against magnetic repulsion \cite{APmicro}. These magnetic bions generate the
$-\cos 2\sigma$ term. A fundamental Wilson loop requires $2\pi$ winding of
$\sigma$. Since adjacent minima differ by $\pi$, the confining
string consists of two domain walls \cite[Fig.~1]{APS}.
A monopole paired with its own antimonopole has neither
charge. These neutral bions give the $\cosh 2b$ term that
stabilizes center symmetry. The prescription for the integral
over the attractive pair's separation gives a relative phase
of $\pi$ between the two bion amplitudes
\cite{PSU,AU,HTA}. Supersymmetry combines the two amplitudes
in $g^{B\bar B}|\partial_B W|^2$. Physical masses depend on
the nonholomorphic metric. The small circle gives access even
to binding energies. Anber and Poppitz \cite{APbound} found
weakly bound states of the light fields with the quantum numbers
of four-dimensional glueballs.

There is a useful test without supersymmetry. In asymptotically
free QCD with $n_f>1$ massless adjoint Weyl fermions and no
scalars there is no superpotential. Each monopole has $2n_f$
zero modes.
At sufficiently small $L$ the magnetic bions still give the
dual photons a mass and confine electric probes. Unbroken continuous chiral
symmetry protects the light Cartan fermions, which remain
massless \cite{Ushort,Ulong,APmicro}. This is a
particularly simple example of confinement without
(\ref{goal}). With extended supersymmetry the extra scalars
and their Yukawa couplings change the answer again. Domurcukg\"ul,
Maity, \"Unsal and Yousef \cite{DMUY} find a cancellation in
the leading magnetic-bion amplitude for $\mathcal N=2,4$
which is absent in $\mathcal N=1$.

\paragraph{Connecting the two regimes.}
Poppitz and \"Unsal \cite{PU} studied the mass-deformed
$\mathcal N=2$ theory with \emph{both} $\mu$ and $L$ available.
On the weakly coupled Coulomb branch, Poisson resummation
relates the sum over winding dyons to a sum over monopole
instantons \cite[Secs.~3.4--3.5]{PU}. Domurcukg\"ul et al.\
\cite[eqs.~(7.4)--(7.6)]{DMUY} make the dependence on the
supersymmetric mass explicit. For inverse bion size
$r_b^{-1}\ll|\mu|\ll m_W$, where $m_W$ is the charged vector
mass, insertions of $\mu$ absorb the extra zero modes. At
leading order $W$ is proportional to $\mu e^{-S_0}$ and the
bion potential to $|\mu|^2e^{-2S_0}$.

Identifying the two mechanisms along a continuous path requires
the absence of an intervening transition. For pure
$\mathcal N=1$ theory this is the conjecture of adiabatic
continuity as $L$ grows \cite{PSU,PoppitzReview}.
Adding a soft gluino mass lifts
the zero modes and allows single monopoles to compete with
bions in the holonomy potential. For the resulting phase
diagrams, including groups with trivial center, see
\cite{PSUall,APT}. For $SU(2)$, Bergner and Piemonte \cite{BP} and
Bergner, Piemonte and \"Unsal \cite{BPU} found evidence for
continuity with light periodic gluinos. The latter study also
shows why the lattice spacing matters. With very few sites
around the circle the Wilson discretization can itself
stabilize the center.
These results leave open the analytic problem of a positive
lower bound uniform as $L\to\infty$. Even a mass positive at
every finite $L$ could tend to zero in the limit. In our use of
the circle only a local coefficient has to agree on the two
geometries.

\subsection{Strings, walls and four-dimensional modes}

In Witten's five-brane description \cite[eq.~(3.7)]{Wbrane},
relative homology gives the $\Z_N$ charge of a confining
string in the $SU(N)$ example. A membrane ending on the five-brane represents the
string, and a string can end on a wall between chiral vacua.
Witten distinguished the regime where the brane geometry is
classical from the limit that isolates the gauge theory.
The tension of a BPS wall is controlled by a difference of
superpotentials. For the physics of the walls and the counting
of their states see \cite{DSh,AV,RSV}. In particular, Acharya and Vafa related the
multiplicity of $k$-walls to a three-dimensional $U(k)$ theory
with a Chern--Simons coupling. After removing the universal
zero mode they predict a reduced wall index of $\binom Nk$
on $T^2$ \cite{AV}. This count concerns excitations in a
different sector from (\ref{goal}).

The modern description uses the electric $\Z_N$ one-form
symmetry acting on Wilson lines. Coupling it to a background
allows fractional instanton number, so a discrete chiral rotation
can change the partition function by a phase. The different
responses of the $N$ vacua account for this mixed anomaly and
constrain the theory on their interfaces
\cite[Sec.~7.4]{GKSW}. Changing the global form of the gauge
group changes the allowed lines and can change the ground-state
count on a torus \cite{AST,Tachikawa}. For example, the
$2\pi$ shift of $\theta$ that exchanges the two $SU(2)$ vacua
exchanges the theories $SO(3)_+$ and $SO(3)_-$
\cite[Sec.~1.5]{AST}. In a fixed $SO(3)$ theory a
noninvertible defect relates the vacua \cite{KOZ}. The
ordinary chiral symmetry used for vacuum counting below
refers to the simply connected theory with no background
for its center. For another global form, the argument in
Appendix~\ref{uv} requires the stated grading of the local
operator algebra on flat patches. It need not extend to a
symmetry of the line operators. Anomaly
matching alone would still allow additional gapless excitations
neutral under these symmetries.

\paragraph{A geometric argument for the gap.}
Acharya \cite{Acharya} proposed an M-theory realization of pure
$\mathcal N=1$ theory. Atiyah, Maldacena and Vafa
\cite[Secs.~3--4]{AMV} related the two sides of a flop of a
three-sphere and described the condensate branches.
In the $G_2$ geometries studied by Atiyah and Witten
\cite[Sec.~6]{AW}, a singular limit supports a four-dimensional
gauge theory of type $A$, $D$ or $E$ on the singular locus.
Other limits are smooth and have no normalizable supergravity
zero modes localized in four dimensions. The proposed smooth
interpolation between these descriptions explains why the
gauge theory should have a gap. The distinction between a change
of coupling at infinity and a normalizable fluctuation is
essential. In spectral language one would also like to exclude
a continuum accumulating at zero, even in the absence of a
massless particle pole.

\paragraph{The scale of the extra dimensions.}
Gauge/gravity duality \cite{Maldacena,GKP,Wholo} gives access
to masses through normal modes of bulk fields. Witten's
calculation in the thermal geometry \cite[Sec.~3.3]{Wthermal}
concerns three-dimensional screening masses. Antiperiodic
boundary conditions break supersymmetry. Among supersymmetric
examples, Polchinski and Strassler \cite{PS} studied a mass
deformation of $\mathcal N=4$ theory, while Klebanov and
Strassler \cite{KSthroat} realized confinement at the end of a
cascade of Seiberg dualities \cite{SeibergDual}.

For the approach to pure $\mathcal N=1$ theory, Maldacena
and N\'u\~nez \cite[eqs.~(17)--(19)]{MN} give a useful scale
comparison. In the D5-brane description the string tension and
the characteristic masses in supergravity satisfy
\[
 T_s=\frac{e^{\phi_{D,0}}}{2\pi\alpha'},\qquad
 M_{\rm glueball}^2\sim M_{\rm KK}^2\sim\frac{1}{N\alpha'} .
\]
Here $\phi_{D,0}$ is the dilaton at the origin. Making the
Kaluza--Klein scale large compared with $\sqrt{T_s}$ requires
$Ne^{\phi_{D,0}}\ll1$, while supergravity requires
$Ne^{\phi_{D,0}}\gg1$. Maldacena and Martelli
\cite[Sec.~2.1]{MMar} explained how the superpotential from
gluino condensation can nevertheless survive the decoupling
limit. This is another example of the different information
available about chiral quantities and physical masses.

There is also a direct comparison of the two confining
backgrounds. Gubser, Herzog and Klebanov \cite[Secs.~3--5]{GHK}
found a normalizable massless pseudoscalar in the noncompact
Klebanov--Strassler geometry, the Goldstone boson of broken
baryon number. The analogous fluctuation in the
Maldacena--N\'u\~nez geometry has divergent norm. The first
example shows why confinement alone cannot establish a gap.
In the second, excluding one zero mode still leaves the
question of a common positive threshold.

\subsection{Spectral measurements and the supercurrent}

The Wilson formulation of Curci and Veneziano \cite{Curci}
leads to a direct test of masses by tuning the gluino mass and
extrapolating to the continuum. For $SU(2)$ and $SU(3)$ the
light scalar, pseudoscalar and spin-$1/2$ channels have masses
consistent with a common massive supermultiplet
\cite{lattice2,lattice}. The gluino condensate has separately
been measured at large $N$ \cite{Bonanno}. Small tori with
't~Hooft flux offer another test of the chiral sector. Tanizaki
and \"Unsal \cite{TU} studied center vortices on $\R^2\times T^2$,
and Anber and Poppitz \cite{APtorus,APhigher} computed gluino
correlators using fractional topological charge on a twisted
$T^4$. These calculations probe the vacuum expectation in
(\ref{factor}), whereas spectroscopy probes measures of the
kind displayed at the beginning of this section.

The supercurrent belongs to the Ferrara--Zumino multiplet
together with the stress tensor \cite{FZ,KSsuper,DS}.
In pure Yang--Mills theory with $\mathcal N=1$ supersymmetry
the anomaly superfield is proportional to
$\tr\mathcal W^\alpha\mathcal W_\alpha$
\cite[Sec.~2]{ABK}. Yonekura \cite[Sec.~4]{Yonekura} explains
how the normalization of the composite operator enters the
anomaly equation. What matters here is a nonzero coefficient
with the same normalization of $S$ in both local identities.

In the holomorphic twist, Budzik, Gaiotto, Kulp, Williams,
Wu and Yu \cite[eq.~(3.40)]{BGK} computed the one-loop
variation which makes a derivative of the twisted stress
current exact. See also \cite[Sec.~2.2.1]{BK}. This motivates
(\ref{curl}). Composite products also require care. Using
the higher operations of Gaiotto, Kulp and Wu \cite{GKW},
Li, Liu and Chang \cite[Theorem~6.4]{LLC} construct a corrected
product which, under the quantum master equation, gives an
associative multiplication on perturbative cohomology.
Identifying such a product with our physical finite part
$\Phi_0$ would require additional matching. Appendix~\ref{uv}
addresses the physical operators directly.

An exact insertion vanishes between supersymmetric vacua. For
two states of energy at most $E$ the charge need no longer
annihilate either of them, but its norm on that subspace is
at most $2\sqrt E$. Section~\ref{background} derives this
estimate. The rest of the argument uses it, together with the
local hypotheses of Section~\ref{input} and the appendices, to
control a generator acting on every state in the sector.

\section{Four-dimensional supersymmetry}\label{background}

In four dimensions $\mathcal N=1$ supersymmetry has four real
supercharges, written as a Weyl spinor $Q_\alpha$ and its Hermitian
conjugate $\bQ_{\dot\alpha}$ \cite{IS,Martin}. Undotted and dotted
indices refer to the two $SL(2,\C)$ factors of the complexified
spin group. A vector is a bispinor,
$P_{\alpha\dot\beta}=\sigma^\mu_{\alpha\dot\beta}P_\mu$,
where $\sigma^\mu$ are the identity and the three Pauli matrices.
A nonzero null vector has rank one, so $n=u z$ with one
spinor of each kind. In the vacuum sector the algebra is
\begin{equation}\label{superalgebra}
 \{Q_\alpha,\bQ_{\dot\beta}\}=2P_{\alpha\dot\beta},\qquad
 \{Q_\alpha,Q_\beta\}=\{\bQ_{\dot\alpha},\bQ_{\dot\beta}\}=0 .
\end{equation}
In particular, for a state $\psi$,
\begin{equation}\label{chargecost}
 \sum_{\alpha=1}^2\left(\norm{Q_\alpha\psi}^2+
           \norm{Q_\alpha^\dagger\psi}^2\right)
                  =4\vev{\psi,H\psi}.
\end{equation}
This identity has two uses. At zero energy the supercharges
annihilate the vacuum. At positive energy they preserve the
spectral subspace $P_E\cH$, and their norms on it are bounded
by $2\sqrt E$. To estimate a supersymmetry variation between two
low-energy states, we can move the charge to the bra and the ket.
Each term gains a factor of $\sqrt E$.

The pure gauge theory contains a connection $A_\mu$ and its
superpartner, an adjoint Weyl fermion $\lambda_\alpha$ called
the gluino. These form the vector multiplet. In superspace the
gauge field strength is described by a chiral spinor superfield
$\mathcal W_\alpha$ whose lowest component is proportional to
$\lambda_\alpha$. The lowest component of
$\tr\mathcal W^\alpha\mathcal W_\alpha$ is our $S$, up to
normalization. We use the same letter for a superfield and its
lowest component when the meaning is clear.

\paragraph{Chiral operators.}
A supercharge acts on a bosonic operator by a commutator and on
a fermionic one by an anticommutator. A chiral operator $\cO$ is
annihilated by both components of $\bQ$.
Since $[P_\mu,\cO]=-i\partial_\mu\cO$, (\ref{superalgebra}) gives
\begin{equation}\label{chiralderivative}
  \partial_{\alpha\dot\beta}\cO
           =\tfrac i2\,\bQ_{\dot\beta}(Q_\alpha\cO).
\end{equation}
This proves (\ref{factor}). In a correlator of separated chiral
operators the Ward identity moves $\bQ_{\dot\beta}$ onto the
other insertions, all of which it annihilates. The correlator
is therefore independent of position. We may move all points
far apart and use clustering in a pure vacuum. With an antichiral
insertion $S^\dagger$, moving the charge gives an additional
term. This is where information about positive energies can enter.

The chiral ring identifies chiral operators whose difference is
a sum $\bQ_{\dot 1}X^{\dot 1}+\bQ_{\dot 2}X^{\dot 2}$.
Multiplication is defined by bringing separated insertions
together in this quotient \cite{CDSW}.

\paragraph{The vacua.}
Take the simply connected group with no center background.
A unit instanton has $2h$ gluino zero modes, so the anomaly
reduces the chiral symmetry to $\Z_{2h}$. Its generator sends
$S$ to $e^{2\pi i/h}S$. Starting with one vacuum, we thus obtain
all $h$ roots of (\ref{ring}). Only fermion parity remains unbroken.

Does each phase of the condensate label a unique vacuum?
For a simply connected gauge group the Witten index is $h$ up to
an overall sign \cite[Secs.~3.1, 4.2]{index}. We make the usual assumption
that in a large periodic box the index counts each infinite-volume
vacuum once, with the same sign. There are then exactly $h$ vacua,
one for each phase. The mass-gap argument applies separately in
each vacuum and does not rely on this count.

\paragraph{A single supercharge.}
Choose a basis $+,-$ for dotted spinors and keep just one
nilpotent charge $q=\bQ_-$. Its cohomology is the space of operators killed by
$q$, modulo those of the form $qX$. For this fixed $q$,
(\ref{chiralderivative}) accounts immediately for derivatives
in the two complex directions $\partial_{\alpha-}$. How are we
to move an insertion in the other two directions? The answer
for $S$ uses the anomaly in the supercurrent multiplet.

\section{The supercurrent and the gluino bilinear}\label{input}

The reason to single out $S$ among chiral fields is that it occurs
in an equation for the currents of spacetime symmetries. The axial
current $J_\mu$, the supersymmetry current and the stress tensor
belong to the Ferrara--Zumino multiplet \cite{FZ,DS,ABK}. Its
superspace equation is
\begin{equation}\label{FZsuperspace}
 \bar D^{\dot\alpha}\mathcal J_{\alpha\dot\alpha}
        =D_\alpha\mathcal X,\qquad \bar D_{\dot\alpha}\mathcal X=0 .
\end{equation}
Here $D,\bar D$ are superspace covariant derivatives. The divergence
of $J$ and the trace of $T$ occur in the highest component of
$\mathcal X$. In pure gauge theory the lowest component is
$X_{\rm an}=c_X S$ up to a constant, where $c_X\ne0$.

Choose a dotted spin frame $(z,z')$ of determinant one, and put
$q=\bQ_{z'}=\bQ_-$ and $q'=\bQ_z=\bQ_+$. In descent equations
we multiply both odd actions by $e^{i\pi/4}$, so that their mixed
anticommutator acts by $2\partial_{\alpha\dot\beta}$. We restore
Hermitian conventions when identifying the stress tensor.

\paragraph{Moving an insertion.}
The component equation $q q' J_\mu=-2c_X\partial_\mu S$ gives
a fermionic one-form $a$ containing the supercurrent,
\begin{equation}\label{a}
         a_\mu(z)=-\frac{1}{2c_X}\bQ_z J_\mu .
\end{equation}
The local identities we will use are
\begin{equation}\label{descent}
     qS=0,\qquad q a_\mu=\partial_\mu S,\qquad
     \partial_\nu a_\mu-\partial_\mu a_\nu=q b_{\nu\mu}.
\end{equation}
The middle equation answers the question at the end of
Section~\ref{background}. In a Euclidean correlator, for any path
$\gamma$ from $x$ to $y$ avoiding the other insertions, we have
$S(y)-S(x)=q\int_\gamma a$.
The last equation says that a smooth deformation of the path with
fixed ends changes the integral by a $q$-variation.

One component of the last equation is special. With
$\partial_{\alpha z}=z^{\dot\alpha}\partial_{\alpha\dot\alpha}$ it is
\begin{equation}\label{curl}
             C(z)=\partial_z^\alpha a_{\alpha z}=qB_* .
\end{equation}
This is the physical operator identity suggested by holomorphic
confinement \cite{BGK}. Appendix~\ref{curlapp} gives an argument
for it from short-distance matching. It implies that left rotations
act trivially in $q$-cohomology (Appendix~\ref{rot}).

\paragraph{Bringing insertions together.}
For distinct real $c_i$ and a unit direction $w$ write
\begin{equation}\label{sites}
 x_i=X+r c_i w,\qquad \Phi_r=\prod_{i=1}^h S(x_i).
\end{equation}
Let $\Phi_0$ be the scalar finite part at $r=0$, obtained by
averaging over $w$ in Euclidean signature and taking the local
finite part of the Wilson expansion. The second identity we need is
\begin{equation}\label{localrel}
                  \Phi_0-\xi\id=qY,\qquad \xi=v^h\ne0 .
\end{equation}
The same $q$ occurs throughout (\ref{descent}) and
(\ref{localrel}). This is stronger than the numerical factorization
(\ref{factor}). In particular, we can insert (\ref{localrel})
between excited states and move $q$ onto either state. It need
not vanish, but (\ref{chargecost}) bounds its action.

Appendix~\ref{uv} explains why a single supercharge suffices for
(\ref{localrel}). It also explains how a nonzero condensate on a
small circle can fix $\xi$ in a local operator identity common to
the two geometries. Only this number is needed from the compactified
theory. We make no continuation of its physical masses.

\section{What the simple root measures}\label{separate}

\subsection*{Two colors}

For $SU(2)$ take $x=X+rw/2$ and $y=X-rw/2$ at equal time.
What is the analogue of $a$ for the product $S(x)S(y)$? We need
a fermionic operator whose $q$-variation translates the whole
product. The product rule gives
\begin{align}
 U_\mu(r)&=a_\mu(x)S(y)+S(x)a_\mu(y),\nonumber\\
 qU_\mu(r)&=\partial_{X^\mu}\big(S(x)S(y)\big).
\end{align}
This is what we mean by a first descendant. Write $S=v+\sigma$.
Then
\begin{equation}\label{two}
 U_\mu(r)=v\big(a_\mu(x)+a_\mu(y)\big)
        +a_\mu(x)\sigma(y)+\sigma(x)a_\mu(y).
\end{equation}
At momentum transfer $k$, the first term is
$2v\cos(r k\cdot w/2)\,a_\mu(X)$. At zero transfer the coefficient
is $2v$, the derivative of $S^2-\xi$ at $v$.

The two ends of the range of $r$ give different kinds of information.
Near $r=0$ we can use the local operator equation (\ref{localrel}).
At large $r$ we can estimate the two fluctuations in each of the
last two terms of (\ref{two}) separately. To use both observations
we keep the first term at a fixed reference separation and move
only the last two terms out to the distance at which the theory
is being observed. This prescription will also make the integral
over intermediate separations converge.

\subsection*{Moving the fluctuations}

For any simple algebra take the $h$ sites in (\ref{sites}) on a
spatial line. The same product rule gives
\begin{equation}\label{U}
 U_\mu(r)=\sum_i a_\mu(x_i)\prod_{j\ne i}S(x_j),
                \qquad qU_\mu(r)=\partial_\mu\Phi_r ,
\end{equation}
where $\partial_\mu$ translates the center $X$. At the collision,
(\ref{localrel}) implies
\[
                      q(U_{0,\mu}-\partial_\mu Y)=0 .
\]
For the component with vector index $\alpha z$ the expression
in parentheses has left spin $1/2$. A left rotation acts
nontrivially on each of its two weight vectors, but trivially on
cohomology. Hence this expression is $q$-exact.

We wish to retain a component of the current under a large boost.
Choose a future null vector $n=u z$, with $u=\bar z$, $n^0=1$,
and $n\cdot w=0$. A boost along the spatial axis of $n$ leaves
every separation fixed. Using (\ref{descent}) to go from the
collision to a fixed separation, chosen as the unit of length,
gives
\begin{equation}\label{initial}
 U_n(1)=\partial_n K_w(z)+qZ_{w,n}+\partial_n Y_>(z,z').
\end{equation}
Here subscripts $n$ denote contraction with $n$. Before taking
the derivative, $K_w$ is linear in $z$ for all the null directions
perpendicular to $w$. $Z_{w,n}$ is an even operator localized
in a fixed bounded region, with boost weight two. $Y_>$ contains
only point fields of dotted spin at least $3/2$. We keep this
last term separate because it can be bounded directly.
Appendix~\ref{finite} gives the finite-part argument.

Subtract the terms with only one fluctuating field,
\begin{equation}\label{W}
       W_r=U_n(r)-v^{h-1}\sum_i a_n(x_i).
\end{equation}
The variation with separation has the simple form
\begin{equation}\label{motionmain}
              \frac{dW_r}{d\log r}=\partial_n N_r+qM_r .
\end{equation}
To see why, move one site at a time. When the derivative hits
$a_n$, use its curl equation to exchange the direction of motion
with $n$. When it hits $S$, use $\partial S=qa$. The product
rule combines the cross terms into $q$ of a product of two $a$'s.
Thus $N_r$ is linear in $z$, and the leading terms of $M_r$
have the forms $r b\sigma$ and $r a a$, with the fields at
distinct sites. The factor $r$ is the displacement in a unit
of logarithmic distance. The full formulas appear in
Appendix~\ref{displace}.

At transfer $k$, subtract $W_1$ from (\ref{initial}) and
use $W_1=W_R-\int_1^R(dW_r/d\log r)\,dr/r$. This gives our
main identity,
\begin{align}
 L_w(k)\,a_n
 &=\partial_n\left(K_w+\int_1^R N_r\,\frac{dr}{r}\right)
    +q\left(Z_{w,n}+\int_1^R M_r\,\frac{dr}{r}\right)
    +\partial_n Y_>-W_R,                                      \label{key}\\
 L_w(k)&=v^{h-1}\sum_i\exp(i c_i k\cdot w),\qquad
 L_w(0)=h v^{h-1}=f'(v).                                     \label{L}
\end{align}
All the phases on the left are evaluated at separation one.
Consequently the coefficient has a smooth inverse near $k=0$,
independent of $R$. A multiple root would defeat this argument.
The first term on the right will disappear when we recover the
curl. We next estimate the remaining terms.

\section{A low-energy estimate for the supercurrent}\label{estimates}

Write $\ce A=\norm{P_E A(0)P_E}$. This is the supremum of the
matrix element of $A$ between any two normalized states of energy
at most $E$. The four-momentum transfer $k$ between such states
has $|k|\lesssim E$, where $|\cdot|$ is a Euclidean norm. We will
also have to consider the case $|k|\ll E$, since a derivative
can be small even when the field itself is large. The subscript
$\tau$ denotes a smooth restriction to $|k|\sim\tau$, possibly
in a fixed angular patch. Put $s=\tau/E$.

\paragraph{The effect of a boost.}
Consider an odd operator $A$ in a bounded region. At sufficiently
large spatial separation its translates anticommute. In a fixed
energy band this implies a bound proportional to $\sqrt V$ for
the norm with spatial momentum transfer restricted to a box of
volume $V$. The square root results from bounding the square of
the norm by an anticommutator.

Boost both states by rapidity $\log(1/E)$ for $E\ll1$, with
energies measured in the reference units of Section~\ref{separate}.
Their energies are now bounded by a fixed constant. The two
transverse transfer widths remain of order $\tau$ and the
longitudinal width is at most of order $\tau/E$. For a component
of boost weight $j$, undoing the boost gives a factor $E^j$.
Consequently
\begin{equation}\label{odd}
 \ce{A_\tau}\lesssim E^j(\tau^2\,\tau/E)^{1/2}
                       =E^{j+1}s^{3/2}\qquad (A\text{ odd}).
\end{equation}
For an even field use the superalgebra to write $2\partial_n A$
as two successive odd variations in both orders. Each inner
variation has weight $j+1/2$. For the outer one we can use
(\ref{chargecost}). Dividing by the transfer along $n$ gives
\begin{equation}\label{even}
 \ce{A_\tau}\lesssim E^{j+1}s^{1/2}
        \qquad (A\text{ even},\quad |k\cdot n|\gtrsim\tau).
\end{equation}
The boost is oriented to expand $k\cdot n$. For a product of
fields at different sites we use only boosts fixing the separations.
The proofs, including the energy bounds at high energy that are
needed for local products, are in Appendix~\ref{estapp}.

For a vacuum-to-state matrix element with timelike spectral
support, both estimates have an extra factor tending to zero at
fixed $s>0$. The reason is that in the boosted frame the relevant
momenta approach the light cone from the inside. Rotation
averaging removes the shrinking angular aperture from the estimate.
What remains is the measure of a narrowing strip \emph{excluding}
the cone itself. This is the origin of the strict inequality in
the scaling estimate below.

\paragraph{Why the integral converges.}
For individual fields the bounds just obtained imply
\begin{equation}\label{dimensions}
 \ce{S-v}\lesssim E^2,\qquad \ce J\lesssim E^2,\qquad
 \ce a\lesssim E^{5/2},\qquad \ce b\lesssim E^3 .
\end{equation}
For $S$ use $\partial_n S=q a_n$ with $a_n$ of weight $3/2$.
For $J$ use its vector character, and for $a$ use (\ref{a}).
The exceptional primitive $B_*$ in (\ref{curl}) has dotted spin two.
These are bounds, valid without any hypothesis of scale invariance.

Measure lengths in units of $r$ so that the sites of (\ref{sites})
have fixed nonzero separations. The two leading kinds of terms
in $M_r$ have precisely the same bound in these units,
\[
       r b\sigma:\quad r\,r^{-3}r^{-2}=r^{-4},\qquad
       r a a:\quad r\,r^{-5/2}r^{-5/2}=r^{-4}.
\]
Every extra factor of $\sigma$ gives another $r^{-2}$. In writing
these powers we used spacelike separation. An intermediate state
in a product can have arbitrarily high energy. Appendix~\ref{product}
explains how locality controls such states without inserting
low-energy projections between the fields.

The even field $M_r$ has boost weight two. Applying (\ref{even})
at the rescaled energy $rE$ gives
\begin{equation}\label{integrable}
 \ce{(M_r)_\tau}\lesssim r^{-4}(rE)^3s^{1/2}
          =\frac{E^3}{r}s^{1/2},\qquad 1\le r\le E^{-1}.
\end{equation}
Thus integration with $dr/r$ is harmless. Had we moved the
linear term as well, the integrand would have included $r b$
alone. Its bound would have been $r^{-2}(rE)^3s^{1/2}$, losing
a power of $E$ upon integration.

\paragraph{Taking the curl.}
Choose $R=E^{-1}$ in (\ref{key}). The bound on $Z_{w,n}$ is
(\ref{integrable}) at $r=1$. The final variation by $q$ supplies
a factor $\sqrt E$. The endpoint $W_R$ contains at least $a\sigma$
and hence has bound $O(E^{9/2}s^{3/2})$. Finally
$\partial_n Y_>$ has bound $O(E^{7/2}s^{5/2})$ by (\ref{odd}).
Thus we know $a_n$ up to a gradient and an error of order
$E^{7/2}s^{1/2}$. At fixed $s$ the error on
timelike states created from the vacuum is $o(E^{7/2})$ by
dominated convergence in (\ref{integrable}).

The gradient depends on $w$. The useful fact is that, on each
circle of null directions perpendicular to $w$, its coefficient
before differentiation is linear in $z$. Several such circles
determine the curl with a uniform bound even at null transfer
(Appendix~\ref{polar}). Taking the curl supplies a factor $\tau$,
and taking one more supersymmetry variation supplies $\sqrt E$.
Thus $Q_\beta C(z)$ and its adjoint obey the shell estimate
\begin{equation}\label{shell}
   O\big(E^{7/2}s^{1/2}\,\tau\sqrt E\big)
      =O(E^5s^{3/2})=O(E^{7/2}\tau^{3/2}).
\end{equation}
The strict improvement on timelike vacuum vectors persists.
The two powers to remember are five in energy and $3/2$ in
relative momentum transfer. They play quite different roles
in the translation Ward identity.

\section{Why translations require a gap}\label{conclusion}

A curl discards some components of the stress tensor. It also
vanishes at zero momentum transfer, precisely where one normally
measures a charge. How can we recover the momentum from it?

\paragraph{A local measurement of momentum.}
The field $Q_\beta C(z)$ and its adjoint give the two Lorentz
components of the real tensor
\begin{equation}\label{hook}
 D_{\alpha\beta\gamma}=\Pi\left(
 \partial_\alpha T_{\beta\gamma}
       +c\,\partial_\gamma F_{\alpha\beta}\right),\qquad F=*dJ .
\end{equation}
Here the indices are spacetime indices. The projection $\Pi$
antisymmetrizes the first two indices and removes the trace and
the completely antisymmetric part. The relative coefficient $c$
is real and fixed by supersymmetry (Appendix~\ref{localapp}).

Ordinarily one integrates $T_{0\mu}$ over space at a given time.
For a commutator with an operator $A$ near the origin we can
average that time over an interval of length $R$, and cut off
the spatial integral outside the causal reach of $A$ during
this interval. The resulting test for $T$ has size $1/R$.
One integration by parts suggests that a test for $\partial T$
should have size one. Appendix~\ref{charge} constructs such
a test $f_\mu$ with the required tensor symmetry. The term
involving $*dJ$ contributes only at the distant spatial boundary,
where it commutes with $A$. Thus for all sufficiently large $R$,
\begin{equation}\label{ward}
  L_R^{(\mu)}=\int d^4x\, f_\mu^{\,I}(x/R)D_I(x),\qquad
                i[L_R^{(\mu)},A]=\partial_\mu A .
\end{equation}
The test is smooth and compactly supported. We need only this
local action of the charge. It is unnecessary to invert a
derivative at zero momentum.

\paragraph{From small to zero.}
Put $B(E)=\max_I\ce{D_I}$, where $I$ runs over tensor
components. Equation (\ref{shell}) gives
\begin{align}
 B(E)&=o(E^5),                                                \label{small}\\
 \max_I\ce{(D_I)_{\le\tau}}&\lesssim E^{7/2}\tau^{3/2},
                            \qquad 0<\tau\le E\ll1 .           \label{low}
\end{align}
The second line follows by summing over smaller transfers, with
a smooth cutoff equal to one near zero. For the first line we
must promote the strict vacuum estimate to an operator bound.
A null momentum contribution to $J_\mu\Omega$ is longitudinal,
and one to $T_{\mu\nu}\Omega$ is proportional to $p_\mu p_\nu$.
Both disappear from (\ref{hook}). This gives the strict estimate
on $D\Omega$. Locality and supersymmetry then imply that an even
measurement of norm one, made in a ball of radius $r\ll E^{-1}$,
differs from its vacuum value by at most $O(Er)$ between low-energy
states. Applying this to a spectral projection of a smeared
field gives (\ref{small}). Appendix~\ref{localapp} gives the
argument, including the uniformity as $E$ varies.

To see what these estimates mean, introduce dimensionless quantities
\[
 b(E)=\frac{B(E)}{E^5},\qquad
 G(E)=\max_{\mu,I}\ce{\partial_\mu D_I},\qquad
 g(E)=\frac{G(E)}{E^6}.
\]
Apply (\ref{ward}) to $A=D_I$ itself. With $R$ of order $1/E$,
intermediate states below $E$ give a bound proportional to
$R^4 B(E)^2$ for the commutator. Dividing by $E^6$, we find
$b(E)^2$. This explains the fifth power in (\ref{small}).
The estimate is quadratic because the field being translated
is the field used to translate it.

There is still a difficulty. The derivative of $D$ may be small
simply because its momentum transfer is small. Split the field
at transfer $\tau=sE$. Below this scale use (\ref{low}). Above
it divide by one component of the transfer on each angular patch.
Summing the inverse derivative bounds costs $O(1/\tau)$. Hence
\begin{equation}\label{interpolation}
 b(E)\lesssim s^{3/2}+\frac{g(E)}{s},\qquad
 b(E)\lesssim g(E)^{3/5}.
\end{equation}
The optimum is $s=g(E)^{2/5}$ for $0<g(E)\le1$.
For larger $g(E)$ use boundedness of $b(E)$, and for $g(E)=0$
let $s$ tend to zero.

Combining the two estimates would give, schematically,
$b\lesssim (b^2)^{3/5}=b^{6/5}$. Since $6/5>1$, a sufficiently
small $b$ would have to vanish. The qualification is that the
commutator also has intermediate states of high energy. To
suppress them one estimates the output on a slightly smaller
energy interval and increases $R$ so that the Fourier transform
of the test is small across the difference of the two cutoffs.
One can make the successive losses of energy summable.
Appendix~\ref{charge} performs the iteration on the intervals
with upper ends
\[
               E_n=\tfrac12 e(1+2^{-n}).
\]
Choose $e>0$ once, small enough that (\ref{small}) starts the
iteration. Then $B(E_n)\to0$. Since $E_n$ decreases to $e/2$
and $B$ is nondecreasing, we have proved the exact statement
\begin{equation}\label{zero}
                      P_{e/2}D_I P_{e/2}=0 .
\end{equation}

\paragraph{States that the stress tensor does not create.}
Take $0<d<e/2$. Equation (\ref{zero}) means that $L_R^{(\mu)}P_d$
can have output only above $e/2$. The transfer is bounded away
from zero, so this operator and the corresponding one for the
adjoint tend to zero in norm as $R\to\infty$. Now take $A$ in
(\ref{ward}) to be \emph{any} product of compactly smeared local
fields. A time translation between $\Omega$ and $P_d\cH$ gives
\[
        H P_d A\Omega
        =\lim_{R\to\infty}P_d[L_R^{(0)},A]\Omega=0 .
\]
The vectors $A\Omega$ are dense and $HP_d$ is bounded. Hence
$HP_d=0$. Uniqueness of the vacuum in this sector proves
(\ref{goal}). A nonzero null momentum could be boosted to
arbitrarily small positive energy, and any timelike momentum
can be boosted to rest. The conclusion is therefore a gap in
invariant mass.

\section{Existence and the mass gap}\label{combine}

The existence proof in preparation \cite{companion} follows the
strategy of the Wilson lattice construction of pure Yang--Mills
theory \cite{WilsonYM}. One first takes the continuum limit at
fixed physical volume and then selects an infinite-volume vacuum.
Here one must control the gauge field and the adjoint Majorana
fermion together, tuning the bare gluino mass to restore the
supercurrent Ward identity.

Suppose that for a given gauge algebra the construction yields
a nontrivial theory in a pure supersymmetric vacuum with the
spectrum condition, local currents, Ward identities and energy
bounds of Appendix~\ref{product}. In this same theory we need the
local identities of Section~\ref{input}, including $\xi\ne0$ in
(\ref{localrel}), the rotation identity on local cohomology
of Appendix~\ref{wardapp}, and the covariant short-distance
expansions of Appendix~\ref{finite}. Under these conditions
(\ref{goal}) follows. In particular, the construction need not
supply a lower bound on the first excitation energy uniform in
the volume and lattice spacing.

These conditions can be studied separately. The condensate fixes
$\xi$, and the reflected correlator (\ref{heat}) tests the bound
on colliding operators. Appendix~\ref{uv} gives physical arguments
for the local identities. Once these inputs are established in the
same continuum limit, the two parts give a rigorous mathematical
proof of existence and a mass gap in the sector constructed.

\paragraph{Acknowledgment.}
I used OpenAI's GPT-6.3 to help develop the proof of the mass gap
under the stated hypotheses. GPT-6.3 wrote the original draft.
I used OpenAI's Codex to revise the literature discussion.
I thank Mithat \"Unsal for drawing my attention to the distinction
between the monopole superpotential and the bion contributions
to the bosonic potential on a small circle.

\clearpage
\linespread{1.045}\selectfont
\appendix
\section{Short distances and the two operator identities}\label{uv}

\subsection{Physical inputs}\label{inputsapp}

We spell out the ultraviolet assumptions used to justify the local
identities. This also separates two uses of asymptotic freedom.
We take the continuum theory as given. In addition we use the
following version of perturbative matching of its local fields.

Use gauge invariant point fields through engineering dimension $d$,
including derivatives, modulo equations of motion and zero fields.
Denote the resulting filtered spaces by $\cV_d$. A supercharge
raises the filtration by at most $1/2$. In running normalizations
at a short distance $t$ these finite spaces have the free on-shell
jet basis, with adjoint color indices contracted to singlets.
The matrices for the rescaled charges tend to the free ones.
We use the leading tree term on a particular block of the first
correction, described below. We also use the free leading coefficient
of one angularly integrated operator product. These assumptions
concern a finite number of engineering dimensions. A nonzero
leading minor of a matrix in the ultraviolet is a nonzero minor
at sufficiently small but finite $t$. This elementary observation
is how information from the asymptotic expansion will be used.

In a product of total dimension $a$ at fixed separated shape and
size $t$, take the Wilson coefficient in degree $j$ to be
$O_\eps(t^{j-a-\eps})$ for every $\eps>0$, allowing logarithms.
Use a covariant expansion through degree $d$ with error
$O_\eps(t^{d+1/2-a-\eps})$ in separated Euclidean matrix elements.
Only the scalar product with $h$ insertions, its descendants and
displacements, and the two-field products in the Ward integrals
are needed. For the spacelike products integrated down to zero we
specify an additional norm condition in Appendix~\ref{finite}.
All subtractions are local and compatible with the linear Ward
identities. In using a small circle we take the same local
prescription on flat contractible patches, independent of the
state. In particular local operator equalities are identities
before choosing a vacuum representation.

We assume a pure Poincar\'e invariant vacuum preserving
supersymmetry. The nonzero index with periodic fermions
\cite{index} supplies supersymmetric ground states in a box.
Passing from them to such a phase requires a locally regular
thermodynamic limit and the implementation of the supercharges
there. A uniform finite-volume gap is unnecessary for the
present argument.

\subsection{Why only the identity survives in one sector}

Here is a useful shortcut to (\ref{localrel}). It uses the classical
invariant theory underlying the chiral ring
\cite{CDSW,Wring,CF}, but requires no classification of all the
quantum operators annihilated by $q$. Assign magnetic weights
$+1/2,-1/2$ to dotted indices $+,-$. At left spin zero consider
\begin{equation}\label{complex}
 \cV_{3h-1/2}[1/2]\ \xrightarrow{\ q\ }\
 \cV_{3h}[0]\ \xrightarrow{\ q\ }\ \cV_{3h+1/2}[-1/2].
\end{equation}
In the middle space retain only operators neutral under the discrete
chiral symmetry $\Z_{2h}$, with the matching shifted charges in
the adjacent spaces. The generator acts by $\lambda\mapsto
e^{\pi i/h}\lambda$ and hence $S\mapsto e^{2\pi i/h}S$.
We use this grading on local operators even when the
transformation permutes the vacua. For the distinction from a
global action on lines see Section~\ref{previouswork}.

At zero coupling, the free equations of motion leave jets with
separately symmetrized dotted and undotted indices. The pairs
for $q$ are the jets of $F_{\alpha\beta}$ and the corresponding
derivatives of $\lambda_\alpha$ with one minus index, and the jets
of $\bar\lambda_{\dot\alpha}$ and those of
$F_{\dot\alpha\dot\beta}$ with one minus index. The inverse on
paired letters, extended as a derivation, anticommutes with $q$
to the number of paired letters. This contracts the pairs also
on invariants and respects the indicated cutoffs. All surviving
dotted indices are plus. At weight zero only the undifferentiated
$\lambda_\alpha$ survive. At weight $1/2$ the surviving monomials
have one jet $\partial_{(\alpha+}\lambda_{\beta)}$ and otherwise
only undifferentiated gluinos.

In canonical normalization the variation of the covariantized jet
contains
\begin{equation}\label{jet}
 q(D_{(\alpha+}\lambda_{\beta)})^A
       =c_0 g f^A{}_{BC}\lambda_\alpha^B\lambda_\beta^C
                 +\cdots,\qquad c_0\ne0 .
\end{equation}
Indeed $q\lambda_\alpha=0$ and $qA_{\alpha+}$ is proportional to
$\lambda_\alpha$. The right side is symmetric in $\alpha,\beta$.
After contracting the free pairs, we use this tree value for
the leading block which replaces one jet by two gluinos in a
monomial. With one interaction the maximal number of outgoing
letters is attained by the classical variation. Extra contractions
lower that number. Equivalently the needed matching assumption
is that on the free classes the block increasing the number of
letters by one is (\ref{jet}) to first order, with remainder
$o(g)$, and no block with a larger increase is present to this
order.

For clarity, one may eliminate the free pairs by choosing
complements $K$ to the free cycles and using $K\oplus qK$ for
the contractible summands at small coupling. The change in this
splitting does not change the first induced differential on free
classes, since a change of representative contributes a free
boundary. For each degree choose independent columns of
(\ref{jet}) on the associated highest rows. The matrix to first
order on their union is triangular in letter number, so its rank
at small nonzero coupling is at least the sum of these ranks.
Thus in the middle of (\ref{complex}) we have to allow at most
the invariants in
\begin{equation}\label{exterior}
 \Lambda(\gC\otimes\C^2)/
       (f^A{}_{BC}\lambda_\alpha^B\lambda_\beta^C).
\end{equation}
Indeed any invariant in this ideal is obtained by replacing one
bracket by the jet and averaging its coefficient tensor over the
compact color and spin groups. The incoming dimension is lower
by $1/2$, as required in (\ref{complex}).

The classical theorem says that the color invariants in
(\ref{exterior}) have basis $1,S,\ldots,S^{h-1}$. Of these only
the identity is neutral. It survives since the expectation of a
variation vanishes in a supersymmetric state. The scalar finite
part $\Phi_0$ is a neutral cycle in the middle space, so
$\Phi_0=\xi\id+qY$. This proves the form of the desired relation
directly for the simultaneous collision in (\ref{sites}).
It avoids identifying a product defined by successive collisions
with one defined by a simultaneous collision.

\subsection{A nonzero coefficient}\label{circle}

To see why $\xi$ is nonzero we can evaluate this relation in any
one supersymmetric state with a nonzero gluino condensate. There
is a convenient weak coupling calculation of such a state. Use a
small spatial circle with periodic fermions, for example with the
simply connected group of the given algebra. In the notation of
\cite{DHK} the fundamental monopoles, including the affine one,
give terms $Y_i$ in the superpotential. Absorbing their nonzero
prefactors in $Y_i$, the equations take the form
\begin{equation}
 {\cal W}=\sum_{i=0}^{\ell}Y_i,\qquad
 \prod_{i=0}^{\ell}Y_i^{k_i^\vee}=K\eta,\qquad
 \eta=\exp(2\pi i\tau_{\rm YM}),\qquad
 \sum_{i=0}^{\ell} k_i^\vee=h .
\end{equation}
Here $\ell$ is the rank, $k_i^\vee$ are the dual Kac labels and
$K\ne0$ includes dimensional factors. Extremizing with a multiplier
for the logarithmic constraint gives $Y_i=k_i^\vee t_0$ with
$t_0^h=K\eta/\prod_i(k_i^\vee)^{k_i^\vee}\ne0$.
The derivative of the critical superpotential with respect to
$\log\eta$ is $t_0$. It is proportional, in the appropriate
four-dimensional normalization, to the gluino condensate.

The mirror description on $T^2$ gives another way to see
these same integers \cite[eq.~(8.1)]{HV},
\cite[Sec.~7.1]{AIVW}. For a simply connected group of type
$A$, $D$ or $E$ the moduli space of flat connections is a
weighted projective space with weights $p_i=k_i^\vee$.
In dimensionless mirror variables $U_i$, with complexified
K\"ahler parameter $t$, the twisted superpotential is
\[
 \widetilde W=\Sigma\Bigl(\sum_i p_iU_i-t\Bigr)+\sum_i e^{-U_i}.
\]
Eliminating the $U_i$ gives $e^{-U_i}=p_i\Sigma$ and hence
$\prod_i(p_i\Sigma)^{p_i}=e^{-t}$. The exponent of $\Sigma$,
which corresponds to $S$, is $h$. Eliminating $\Sigma$ first
gives the affine Toda constraint
$\prod_i(e^{-U_i})^{p_i}=e^{-t}$. The two descriptions thus
agree on the chiral equation without identifying their kinetic
metrics.

The calculation of $\xi$ follows the observation of Witten
\cite[Sec.~5]{Wring}. We assume the common local prescription of
Appendix~\ref{inputsapp}. From the circle calculation we use only
the nonvanishing of the condensate. The bion potential of
Section~\ref{previouswork} determines masses in the small-circle
effective theory and plays no role in this identification.
Separated chiral expectation values are independent of position
by the supersymmetry Ward identity. They factorize by taking the
points far apart in noncompact directions. Taking the same points
arbitrarily close in a flat patch gives
$\xi=\vev S_{\rm circ}^{\,h}\ne0$. Applying the same reasoning
in our original vacuum gives $\xi=v^h$. In particular there was
no need to follow a pole in a two-point function as the radius
of the circle was varied. One may equally well use the familiar
quantum chiral relation \cite{CDSW,Wring} with the local
prescription of (\ref{localrel}) as input.

\subsection{The curl of the supercurrent}\label{curlapp}

Write $p_\alpha=\partial_{\alpha+}$, $d_\alpha=\partial_{\alpha-}$,
$j_\alpha=J_{\alpha+}$ and $l_\alpha=J_{\alpha-}$. Raise spinors
with the antisymmetric matrix $\varepsilon_{12}=1$. In the descent
convention the Ferrara--Zumino equations imply
\begin{equation}\label{FZ}
 qj-q'l=Q X_{\rm an},\qquad
 Q^\alpha J_{\alpha i}\ \propto\ \bQ_i\overline X_{\rm an}.
\end{equation}
It follows that $q q' J_\mu=-2c_X\partial_\mu S$, as used in
(\ref{descent}). Put $c_1=-1/(2c_X)$. Since
$a_{\alpha-}=\tfrac12 Q_\alpha S+c_1q j_\alpha$,
\begin{equation}
 d_\alpha a_\mu-\partial_\mu a_{\alpha-}
       =q\left(\tfrac12 Q_\alpha a_\mu-c_1\partial_\mu j_\alpha\right).
\end{equation}
When both indices are minus one can antisymmetrize the primitive.
It remains to show that $C=p^\alpha a_{\alpha+}$ is exact.

The candidate primitive is the spin-two field $B$ with free
symbol $\tfrac12\tr F_{++}^2$, where $F_{++}$ is the dotted
gauge curvature. In this subsection only, we use $F$ for gauge
curvature. At dimension at most four this is the only left scalar
of dotted weight two. In dimension at most $9/2$ the closed
left scalars of weight $3/2$ form just the line of $C$.
To check the latter count, the free candidates are
$\tr\bar\lambda_+F_{++}$, the contraction of $\lambda$ with
$\partial_+F_{++}$, and $f_{ABC}\bar\lambda_+^A\bar\lambda_+^B
\bar\lambda_+^C$. A derivative contracted on $\lambda$ vanishes
by the free equation. The first and third variations have independent
nonzero terms of types $F_{-+}F_{++}$ and $F_{-+}\bar\lambda_+^2$.
Their rank persists at short distances. Meanwhile $C$ is closed by
antisymmetry and nonzero by its free symbol. Thus $qB$ is a
multiple of $C$.

The perturbative lifting of this class in the holomorphic twist
is computed in \cite[eq.~(3.40) and Appendix C]{BGK}. We include
an argument that tests nonvanishing directly on physical local
operators. It requires just the free leading comparison of the
shell integral below, in addition to the power counting already
specified.

Suppose $qB=0$. In complex Euclidean coordinates $(z_1,z_2;y_1,y_2)$
with $p_\alpha=\partial/\partial z_\alpha$,
$d_\alpha=\partial/\partial y_\alpha$, put
$y=(-\bar z_2,\bar z_1)$. Here $z_\alpha$ are coordinates,
unrelated to the polarization spinor. Fix $i$ and define
\begin{equation}
 D_{m,\chi}=\int d^4x\,z_i^m
       ((d_1\chi)Q_2B-(d_2\chi)Q_1B),\qquad
 A_m=D_{m,\chi_t} S(0)
\end{equation}
where $\chi_t=\chi(x/t)$ is one inside a ball and vanishes
outside a larger ball. The shell is closed under $q$ by integration
by parts. For a test $f$ supported off the origin,
\[
 D_{m,f}=-\tfrac12 q\int d^4x\, z_i^m f Q_1Q_2 B .
\]
Translate both insertions in $A_m$ by $p_i$ and integrate by
parts at the outer insertion. Using $p_i S=q a_{i+}$ gives
\begin{align}
 m A_{m-1}&=qU_m-p_i A_m, \nonumber\\
 U_m&=-D_{m,\chi_t}a_{i+}(0)
       +\tfrac12\int d^4x\,z_i^m (p_i\chi_t)(Q_1Q_2B)(x)S(0).
\end{align}
Here the index $i$ is a spinor index, with no sum. Iteration gives
\begin{equation}\label{shellid}
 A_0=q\sum_{m=1}^{5}\frac{(-p_i)^{m-1}}{m!}U_m
             +\frac{(-p_i)^5}{5!}A_5 .
\end{equation}
The effective dimensions of $A_m,U_m$ are $9/2-m,5-m$.
In fixed separated correlators one can move total derivatives
and charges onto the spectators. The last term in (\ref{shellid})
is $O_\eps(t^{1/2-\eps})$. Expand each $U_m$ through $5-m$ with
the same accuracy. After the indicated derivatives every primitive
lies in $\cV_4$. Project to left spin zero and dotted weight
$3/2$. Only $qB$ could contribute. Under our supposition the
projected coefficients of $A_0$ through $9/2$ therefore vanish
to positive order in $t$.

For precision, use running fields at unit distance in coordinates
$x/t$, including a factor $t^{d}$ for an operator of dimension $d$,
up to logarithms and lower mixing. Both $B$ and $S$ have unique
leading channels with their quantum numbers. The conversion of
$A_0$ to the running shell includes $t^{9/2}$ up to logarithms,
and the inverse basis change on the output costs at most
$O_\eps(t^{-9/2-\eps})$. Thus the projected running coefficient
would tend to zero. We have used that the local coefficients can
be tested by a finite set of separating correlators. The free
leading matching we require is for this very coefficient, with
the rescaled charge $\sqrt t\,Q$.

It is easy to compute it. Set $s=z_1y_2-z_2y_1$, $u_\beta=p_\beta s$
and use a radial cutoff $\chi(s)$. In the free theory
$Q_\gamma B\propto\tr F_{++}p_\gamma\bar\lambda_+$ and the
fermion contraction is proportional to $p_\beta s^{-1}$. Hence
\[
 \varepsilon^{\alpha\gamma}(d_\alpha\chi)
                p_\gamma p_\beta s^{-1}
                  =-2\chi'(s)\frac{u_\beta}{s^2}
\]
in the convention $\varepsilon^{12}=1$. The constant term in
$F_{++}(x)$ integrates to zero. In the linear term the angular
averages of $u_\beta z_\alpha$ and $u_\beta y_\alpha$ are
$s\delta_{\alpha\beta}/2$ and zero. The radial integral is a
nonzero multiple of $-\int_0^\infty\chi'(s)\,ds=1$. This leaves
\[
             \tr(\lambda_2 p_1 F_{++}-\lambda_1 p_2 F_{++}),
\]
up to a nonzero factor. This is precisely the free curl and is
nonzero modulo the free equations. This contradiction proves
$C=qB_*$ with $B_*$ a multiple of $B$. Notice where the
interaction entered the argument. In the free theory the anomaly
coefficient $c_X$ vanishes, and the step $p_iS=q a_{i+}$ used in
(\ref{shellid}) is unavailable.

\section{Rotations and the collision of the insertions}\label{rot}

\subsection{A rotation Ward identity}\label{wardapp}

We give some details of the rotation argument because it is
important that exactness be an assertion about point operators.
Use the notation of (\ref{FZ}) and write $\equiv$ modulo $q$.
Put $\widetilde a=q'j$, $\widetilde C=p^\alpha\widetilde a_\alpha$,
$A_{\alpha\beta}=Q_\beta\widetilde a_\alpha$, and
\[
 v_0=d^\alpha j_\alpha-p^\alpha l_\alpha\equiv
             Q^2X_{\rm an}/2,\qquad Q^2=-2Q_1Q_2 .
\]
The symmetric part of $(Q_\beta\bQ_k-\partial_{\beta k})J_{\alpha i}$
is proportional to $T_{\mu\nu}-g_{\mu\nu}\tr(T)/3$.
Subtract its metric trace times $g_{\mu\nu}$ to recover $T$ in
the same normalization. Substitution of (\ref{FZ}) gives the
following blocks, up to this common normalization,
\begin{align*}
 T_{++}&=A+\tfrac12 p j^t-\tfrac32 j p^t,&
 T_{--}&\equiv \tfrac12(d l^t+l d^t),\\
 T_{+-}&\equiv L-\tfrac34 v_0\varepsilon,&
 T_{-+}&\equiv L+\tfrac34 v_0\varepsilon,\\
 L&=\tfrac34(d j^t+j d^t)-\tfrac14(p l^t+l p^t).
\end{align*}
Here $(jp^t)_{\alpha\beta}$ means $p_\beta j_\alpha$.
One way to check the trace terms is to use
$Q^\alpha\widetilde a_\alpha=2p^\alpha j_\alpha$.
The symmetric mixed block before trace subtraction is
$L+v_0\varepsilon/4$.

For a left rotation take velocities $(\xi_1,\xi_2)=(Mz,My)$
in the coordinates of Appendix~\ref{curlapp}, $\tr M=0$.
With a cutoff $f$ constant one near the insertion, the stress
tensor flux is proportional to
\begin{align}
 &\int\left[\xi_1^t(T_{++}\varepsilon df-T_{+-}\varepsilon pf)
            +\xi_2^t(T_{-+}\varepsilon df-T_{--}\varepsilon pf)\right]
                 \nonumber\\
 &\hspace{35mm}\equiv \int \xi_1^t(A\varepsilon df-v_0 pf).
                                                        \label{rotflux}
\end{align}
In this formula $df$ denotes the column of the two $d_\alpha f$.
For example, on substituting the blocks the difference has the form
$\int(\partial_i f)N_{ij}^{\rho}\partial_j J_\rho$.
The coefficients are antisymmetric in $i,j$ and obey
$\partial_j N_{ij}^{\rho}=0$ by $\tr M=0$. Hence the integral
vanishes by parts. Write $Mz=\varepsilon p g$ for a quadratic
$g(z)$. Integrating once more, (\ref{rotflux}) reduces to
\begin{equation}
 -\int(d^\gamma f)g Q_\gamma\widetilde C,\qquad
 d^\gamma Q_\gamma\widetilde a_\alpha
 =\tfrac14(qQ^2-Q^2q)\widetilde a_\alpha
 \equiv p_\alpha v_0 .
\end{equation}
Since $\widetilde C$ is $q$-exact, $Q_\gamma\widetilde C$ is
equivalent to $2d_\gamma$ of a primitive. The integral vanishes
modulo $q$ by $d_\gamma g=0$ and $d^\gamma d_\gamma=0$.

Insert a closed field $O$ at the center. The rotation of $O$ is
therefore $q$ of a shell insertion. Shrink the shell and expand
the primitive to a fixed sufficiently high dimension. Its
variation tends in separated correlators to the rotation of $O$.
The image of $q$ on the fixed finite-dimensional space is closed,
so the rotation is $q$ of a point field. Taking a Cartan generator
on the two weights of a left spinor proves the assertion used in
(\ref{initial}).

\subsection{Displacing the sites}\label{displace}

Write $a_{i,\mu}=a_\mu(x_i)$, $P_i^{\,S}=\prod_{j\ne i}S(x_j)$,
and $P_{ij}^{\,S}=\prod_{\ell\ne i,j}S(x_\ell)$. Displace $x_i$
by $d_i$ at fixed spin frame. At separated points the product
rule and (\ref{descent}) give
\begin{equation}\label{motion}
 \delta U_\mu=\partial_\mu\sum_i a_{i,d_i}P_i^{\,S}
     +q\left(\sum_i b_{i,d_i\mu}P_i^{\,S}
       +\sum_{i\ne j} a_{i,d_i}a_{j,\mu}P_{ij}^{\,S}\right).
\end{equation}
The order of the odd factors in the last term matters. Acting
on the second one, $q$ gives the minus sign needed to cancel
$\partial_\mu P_i^{\,S}$ in the gradient. Acting on the first
one, it produces the motion of $S_i$ in every summand with
$a_{j,\mu}$, $j\ne i$.

For $d_i=rc_iw$, subtract the variation of
$v^{h-1}\sum_i a_{i,n}$. The fields in (\ref{motionmain}) are
\begin{align}
 N_r&=\sum_i a_{i,d_i}(P_i^{\,S}-v^{h-1}), \nonumber\\
 M_r&=\sum_i b_{i,d_i n}(P_i^{\,S}-v^{h-1})
       +\sum_{i\ne j}a_{i,d_i}a_{j,n}P_{ij}^{\,S}.              \label{NM}
\end{align}
In particular no term proportional to $r b$ alone occurs in $M_r$.

\subsection{Finite parts and the angular dependence}\label{finite}

Here is the regularity of the spacelike expansion used in passing
from a local identity to a separated one. For the finitely many
words in (\ref{sites}), (\ref{U}), (\ref{motion}), including
displacements $d_i=O(r)$, use a common sufficiently high truncation
on a fixed spatial ray. We require
\begin{equation}\label{OPE}
 A(r,w)=\sum_\ell c_\ell(r,w)\cO_\ell+\cR(r,w),\qquad
 \norm{(1+H)^{-l}\cR(r,w)(1+H)^{-l}}=O(r^\delta)
\end{equation}
for some $l<\infty$, $\delta>0$. Here the local coefficients are
the spacelike restrictions of the Euclidean ones and are locally
integrable away from zero. The exponents can depend on the finite
list. Energy weights can be increased for derivatives, charges
and adjoints. This is a short-distance assumption on matrix
elements, stronger than a formal expansion inside a vacuum
expectation value. Related spacelike expansions under microscopic
phase space hypotheses are discussed in \cite{Bost}. We give
a sufficient test using reflected correlators in
Appendix~\ref{test}.

Take a common linear extension of ordinary limits to the finite
span of scalar coefficient functions at the lower endpoint $b=0$,
including the coefficients of integrals from $b$ to $1$ with
measure $dr/r$. Use the ordinary weighted limit for the remainders.
This defines the finite part $\fp$. It preserves linear relations,
since convergence in a finite-dimensional space of independent
fields implies convergence of the coefficients. In particular, we
can integrate a differentiated identity from $b$ to $1$ and then
take its finite part. A compact time smear of such an integral is
local in a fixed enlargement of the segment and has polynomial
energy bounds. This follows by applying (\ref{OPE}) to the
subtracted integral and using the energy blocks described below.

For the angular problem, write $V$ and $Z'$ for the first and
second primitives in (\ref{motion}). Use $d_i=rc_i\,\delta w$
to view them as one-forms on the Euclidean unit sphere. Superscript
$0$ will denote a directional finite part. Equivariance under
$Spin(4)$ implies that the angular dependence of each local
coefficient involves only finitely many spherical harmonics.
The finite part can therefore be taken equivariantly. Set
$\mathcal L=\Delta_{S^3}^{-1}\operatorname{div}_{S^3}$ with zero
mean. Equation (\ref{motion}) gives
\[
 U_\mu^0(w)-U_{0,\mu}=\partial_\mu\mathcal L V^0+q\mathcal L Z'^0_\mu .
\]
This equality follows also by angular integration by parts in
fixed separated correlators. For the radial variation use instead
$d_i=rc_iw$ and add $\fp\int_b^1(V,Z')\,dr/r$. Only the radial
integral is taken on an actual spatial ray in the Hilbert space.

Choose $Y$ in (\ref{localrel}) of left spin zero and dotted weight
$1/2$. Its spin-$1/2$ part is linear in $z$ and the remaining
part is $Y_>$. The left rotation identity makes
$U_{0,\alpha+}-\partial_{\alpha+}Y$ exact, with a primitive of
left spin $1/2$ and dotted weight $3/2$. Contracting with $u$
gives weight two under the indicated boost. The angular operation
on local tensors is equivariant under the stabilizer of $w$ and
hence under its complexified Lie algebra. The boost fixing $w$
therefore gives the angular primitive the same weight as the radial
one. In both, $a_{i,d_i}$ has weight $1/2$, $a_{j,n}$ has weight
$3/2$ and $b_{i,d_i n}$ has weight two. This follows from
(\ref{a}) and the two components of $b$ constructed in
Appendix~\ref{curlapp}. All gradient primitives other than $Y_>$
are linear in $z$. These observations prove (\ref{initial}).
A fixed boost can be passed through (\ref{OPE}), since $1+H$
and its fixed Lorentz transform are comparable by the spectrum
condition.

\section{Estimates from locality and boosts}\label{estapp}

\subsection{Energy bounds and separated products}\label{product}

We state the operator conventions explicitly. We use a positive
metric, a graded local field algebra, a cyclic vacuum unique among
translation invariant vectors in its sector and a joint translation
spectrum in the forward cone. The physical supercharges obey
$\{Q_\alpha,Q^\dagger_\beta\}=2P_{\alpha\dot\beta}$ and commute
with translations. Local fields and their adjoints are forms on
$\Dinf=\bigcap_l\operatorname{Dom}(1+H)^l$, with
$\ce A\le C(1+E)^m$. Smooth compact smears preserve $\Dinf$ and
have closures affiliated with the algebra in any slight enlargement
of their support. Products of such smears on $\Omega$ are dense
in energy norms. We use the translation, rotation and supersymmetry
Ward identities on this domain, also after Euclidean continuation
away from coincident points. We take the bounded local algebras to be generated by the
affiliated field closures. We explain below the locality statement
needed when a charge is applied to a smoothed bounded operator.

A smooth multiplier in transfer $k=p'-p$ acts by convolution on
translates of a field. Its norm cost is at most the $L^1$ norm of
the inverse transform, unchanged by a nonsingular linear rescaling
of the argument. In particular the cost of a derivative on a
shell of radius $\tau$ is $O(\tau)$ and that of division by $k(n)$
on an appropriate patch is $O(\tau^{-1})$. Smooth slightly larger
cutoffs are implicit. In unit energy intervals $I_j=[j,j+1)$,
a time smear by $f$ satisfies
\begin{equation}\label{block}
 \norm{P_{I_j}A(f)P_{I_k}}
  \le C_N(1+j+k)^m(1+|j-k|)^{-N}p_N(f)
\end{equation}
where $p_N$ is a Schwartz seminorm. Indeed, restrict $\widehat f$
smoothly to the interval of possible differences before taking its
inverse transform. The argument works also for spacetime smears.
It proves the stated smoothness assertions for time smears at
fixed spatial positions by spatial regularization.

We use the following consequence of locality. Polynomial bounds
on the individual fields, uniform in a choice of units, give
uniform polynomial bounds on their product at distinct fixed
spatial points in those units. To see this, decompose the individual
time transfers into smooth boxes according to their largest size
$K$, taken dyadically. Between energies at most $L$, the sum of
the transfers has modulus at most $L$. For $K\gg 1+L$ one factor
must lower energy by at least $cK$, for a constant depending on the
number of sites. The boxes may be chosen of width a sufficiently
small fixed fraction of $K$, with a bounded number per shell.
Move the lowering factor to the right, where it annihilates $P_L$.
To commute it, truncate the time convolution kernels at a small
fraction of the spacelike margin, use graded locality and then
restore the kernels. The tails are $O(K^{-N})$ in each fixed
Schwartz seminorm for arbitrary $N$. The other costs are polynomial
by (\ref{block}). The remaining shells $K\lesssim1+L$ are bounded
directly. This proof also applies to derivatives and supervariations,
and by compact mollification defines the equal-time products.

In particular, if $\ce A\le C E^\Delta$ for $E\le1$, the family
$r^\Delta A(rx)$ with Hamiltonian $rH$ has a uniform polynomial
bound at all scaled energies for $r\ge1$. For scaled energies
$L\le r$ this follows from the assumed low-energy bound, and
for $L>r$ it follows from the high-energy polynomial bound.
The scaled supercharges are $\sqrt r\,Q$. This explains the
multiplication of the powers of $r$ in (\ref{integrable}).

\subsection{Anticommutation and the strict estimate}\label{boost}

Take a compact smooth time smear of an odd field in a fixed bounded
region, with Fourier transform nonzero on the bounded band of
interest. Call the result $A$, and its spatial translates $A_x$.
The anticommutator $\{A_x^\dagger,A_y\}$ vanishes beyond a fixed
spatial separation, and its norm between fixed cutoffs is bounded
by (\ref{block}). Positivity and the convolution inequality give
\begin{equation}
 \norm{\int f(x)A_x\,d^3x\,P_L}^2
 \le \norm{\int\bar f(x)f(y) P_L\{A_x^\dagger,A_y\}P_L\,d^3x\,d^3y}
 \le C_L\norm f_2^2 .
\end{equation}
Undoing the time smear on the band costs a bounded multiplier.
A spatial momentum box of widths $b_i$ thus gives a factor
$O((b_1b_2b_3)^{1/2})$ by choosing a slightly enlarged smooth cutoff.

In a boost of rapidity $\log(1/E)$ the spatial transfer widths are
$O(\tau),O(\tau),O(\tau/E)$. With the convention
$U_\eta^{-1} A U_\eta=e^{j\eta}A$ at the origin, undoing the
boost gives $E^{j-1/2}\tau^{3/2}$, proving (\ref{odd}). For an
even component of weight $j$, the identity
$2\partial_n A=(Q_u\bQ_z+\bQ_z Q_u)A$ uses odd inner variations
of weight $j+1/2$. The outer charge costs $O(\sqrt E)$ and the
derivative inverse costs $O(1/\tau)$, proving (\ref{even}).
For a point field of Lorentz type $(j_1,j_2)$ one can use
$j=j_1+j_2$ for all components. The rotated extremal boost
components span the tensor. Under spatial rotations the product
of opposite extremal weights has nonzero projection on every
spin from $|j_1-j_2|$ to $j_1+j_2$. The spanning directions can
be chosen in any open admissible set and then on finitely many
transfer patches. For separated products only the stated components
with boosts fixing their offsets are used.

Whenever the transfer bounds have a positive power of $\tau$, the
dyadic sum recovers the centered field. Indeed a remaining term at
zero transfer is constant under translations, as the compressed
translates are bounded. Average the field with a normalized smooth
four-dimensional kernel dilated in a spacelike cone away from zero.
On smooth local vectors one can move the average through the other
fields by locality. Applied to $\Omega$ it tends in energy norms
to the vacuum term by the spectrum condition and uniqueness of
$\Omega$. The polynomial bounds extend this weak convergence to
vectors of bounded energy. This justifies the centering used in
(\ref{dimensions}).

For the strict estimate let $\psi=A\Omega$ after the fixed time
smear, and let $\mu$ be its joint spectral measure. Its spatial
projection has bounded density. In fact the Fourier transform of
the vacuum anticommutator, a bounded function of compact spatial
support before transformation, dominates this measure. Orient
the boost along the third axis. The relevant boosted timelike
region $\mathcal B_E$ lies in
\[
 p^0\le C,\qquad |\mathbf p_\perp|\le CE,\qquad
       0<p^0-|\mathbf p|\le p^0-p^3\le CE^2 .
\]
Smooth $\psi$ by rotation averaging with an approximate identity
$f_\delta$ on $\mathrm{Spin}(3)$, with Haar measure of mass one,
and call the result $\psi_\delta$.
The fraction of angles in the transverse window is at most
$C\min(1,E^2/|\mathbf p|^2)$. By Cauchy--Schwarz,
\begin{equation}
 E^{-2}\norm{\id_{\mathcal B_E}\psi_\delta}^2
 \le C\norm{f_\delta}_2^2
 \int_{\substack{p^0\le C\\0<p^0-|\mathbf p|\le CE^2}}
                  \frac{d\mu(p)}{|\mathbf p|^2}.
\end{equation}
The integral tends to zero for fixed $\delta$ since
$|\mathbf p|^{-2}$ is locally integrable in three dimensions.
For the residual field $A-A_\delta$, both vacuum norms, including
that of the adjoint, tend to zero with $\delta$. The spatial
density bound is therefore $o_\delta(1)$, with a common
localization radius. The projected volume is $O(E^2)$.
Taking the limits in this order gives a norm $o(E)$ on the
boosted timelike region. This proves the strict version of
(\ref{odd}) at fixed $s>0$, and the even case follows by the
same inner variations, since charges preserve spectral support.
For (\ref{integrable}) only fixed $r$ needs this improvement.

\subsection{Removing the gradient}\label{polar}

At fixed nonzero transfer regard $k$ as a bispinor. Write
$A(u,z)=u^\alpha A_{\alpha\dot\beta\dot\gamma}
z^{\dot\beta}z^{\dot\gamma}$ for $a_n$ and $k(u,z)=u^t k z$.
We need to recover $A$ modulo $k(u,z)Y(z)$, $Y$ linear, from
its restrictions to the circles $w(u,z)=0$, allowing a different
$Y_w$ on each. Division by $L_w(k)$ in (\ref{key}) is harmless
on small shells and independent of the point of the circle.

Consider first zero errors. A form of bidegree $(1,2)$ vanishing
on the real circle vanishes on its complexification, so
\begin{equation}
                 A=kY_w+wL'_w
\end{equation}
with $L'_w$ linear. Indeed $w$ is invertible, and restriction to
the complex curve amounts to making $u$ proportional to
$\varepsilon w z$, giving a binary cubic. Four distinct samples
suffice. Thus $\det(kz,A(z))$ is divisible by $\det(kz,wz)$ for
each $w$. For generic spatial $w$ these quadratics have infinitely
many projective classes. For invertible $k$ the kernel of the map
on all matrices $w$ is the line of $k$. For rank one the kernel
consists of matrices with image in $\im k$ and intersects the
traceless spatial hyperplane in dimension one. In either case
the range on spatial matrices has dimension at least two.
A nonzero cubic has at most three projectively distinct quadratic
divisors. Consequently the determinant vanishes, whence $L'_w=0$
for generic $w$ and $A=kY$.

Choose four such distinct quadratics and four samples on each
circle avoiding zeros of $k(u,z)$. The resulting linear system
has just the common gradient kernel, and the auxiliary $Y_w$ are
unique for fixed $A$. A nonzero minor, after normalizing $k$ by
$|k|$, gives smooth recovery of the quotient locally in direction.
Use a finite cover of the transfer sphere. The resulting smooth
shell multipliers have uniformly bounded convolution costs.
The contraction $k_z^\alpha A_{\alpha}(z)$ kills the gradient
and adds a factor $O(\tau)$. This works across $k^2=0$, with no
inverse power of invariant mass. In particular no estimate on
the integral of $N_r$ in (\ref{key}) was needed.

\section{From the vacuum to arbitrary states}\label{localapp}

\subsection{The real tensor and the light cone}

Restore physical supercharges, writing $p_a=-i\partial_{az}$ in
this paragraph and dropping the overall constant in $C$. The
Ferrara--Zumino equations give, with real $\kappa\ne0$,
\begin{align}
 Q^a\bQ_z j_a&=2p^a j_a,\qquad
 Q_{(b}\bQ_z j_{a)}=\kappa T_{az,bz}+p_{(b}j_{a)},\nonumber\\
 Q_b\bQ_z j_a&=\kappa T_{az,bz}+\tfrac32 p_b j_a-\tfrac12 p_a j_b,\\
 Q_b(p^a\bQ_z j_a)&=-i\kappa\partial_z^a T_{az,bz}
                  -\tfrac32\partial_{bz}\partial_z^a j_a .
\end{align}
Let $\lambda_*=\pm i$ be the eigenvalue of the Lorentzian star
on the two-form component tested by $\varepsilon_{ac}F_{az,cz}$.
On contracting (\ref{hook}) with
$(\mathcal R_zD)_b=\sum_{a,c}\varepsilon_{ac}D_{az,cz,bz}$
one finds
\[
 (\mathcal R_zD)_b=-\partial_z^a T_{az,bz}
                   -2c\lambda_*\partial_{bz}\partial_z^a j_a .
\]
The trace and three-form disappear. Thus the last variation above
equals $i\kappa\mathcal R_zD$ for $c=3/(4i\kappa\lambda_*)$,
which is real. Polarizing in $z$ and adjoining the conjugate gives
the two parts $(1/2,3/2)$ and $(3/2,1/2)$ of the traceless tensor.
Apply the descent estimate also to the adjoint identity, reversing
the transfer. This proves (\ref{shell}) for all of $D$.

At a nonzero null momentum the positive matrix of two-point
spectral measures has a range carrying a finite-dimensional
unitary representation of the little group. To see this without
assuming isolated particles, restrict the covariant matrix measure
to the punctured cone. It has a smooth density relative to invariant
cone measure, as follows by averaging its covariance identity with
a smooth compactly supported function of integral one on the
Lorentz group. The orbit map is a submersion. The stabilizer acts
on the density by congruence, hence unitarily on its range in a
suitable metric. Null rotations are unipotent on a finite tensor
representation and so act trivially there. Their invariant vectors
are multiples of $p$, and their invariant symmetric two-tensors are
linear combinations of $p\otimes p$ and the metric. Conservation
of $T$ removes the metric. The curls in (\ref{hook}) therefore
annihilate all these amplitudes. The point $p=0$ gives no
contribution to a derivative. Summing (\ref{shell}) with the
strict timelike estimate gives
\begin{equation}\label{strictvac}
       \norm{P_E D_I\Omega}=o(E^5),\qquad B(E)=O(E^5).
\end{equation}
In the second estimate any remainder at zero transfer vanishes
directly because $D$ is a derivative.

\subsection{A small local measurement}

Let $A$ be an even contraction in a double cone of radius $r$.
We claim that
\begin{equation}\label{smallball}
 \norm{P_E(A-\omega(A))P_E}\le CEr,\qquad Er\le1,
                   \qquad \omega(A)=\vev{\Omega,A\Omega}.
\end{equation}
Use $rH,\sqrt r\,Q$ as the energy and charges, and put $e=Er$.
In these units the region has radius one. Smooth $A$ by a fixed
compact translation average with Fourier transform bounded away
from zero on the unit transfer band. Its time derivatives are
bounded uniformly in $A$. For a Hermitian odd charge $Q_0$ whose
square generates a null translation, the odd variation
$[Q_0,A]$ of the smoothed operator obeys uniform energy bounds by
$\norm{Q_0P_L}\lesssim\sqrt L$ in the scaled units. At spacelike
separation its anticommutator with the corresponding variation
of another even operator vanishes. Indeed the graded Jacobi
identity reduces it to the commutator of a derivative with the
remote operator, using locality of the first variation.

Use four such squares spanning translations. On each angular
patch divide by a nonvanishing transfer component. The first
variation costs $C\tau^{3/2}$ by spatial anticommutation at fixed
energy, the second charge $C\sqrt e$, and division costs
$C/\tau$. Summing over $\tau\lesssim e$ gives $Ce$. Remove the
zero transfer term as in Appendix~\ref{boost} and undo the
smoothing by a fixed multiplier. This proves (\ref{smallball})
uniformly over the unit ball of the even algebra. In particular
it applies to local projections.

There is a domain point in this argument. Here are details if
locality of the smoothed variations is initially given only on
the generating fields. For a Hermitian even smoothed $A$, put
$Y=i[Q_0,A]$ and $T_0=i\Gamma Y$ where $\Gamma$ is fermion parity.
Then $T_0$ is symmetric on $\Dinf$ and commutes there in the
ordinary sense with every field smear $F$ spacelike to $A$.
This follows from graded Jacobi applied to $A,F,Q_0$, since the
variation of $F$ is local. Write $N=1+H$ in the current units and
$T_L=P_L T_0P_L$. All iterated time derivatives of $T_0$ are
bounded on the $N^{1/2}$ domain, by the charge bound and translation
smoothing. For each integer $m\ge1$ it follows that
\[
 \norm{[N^m,T_L]\psi}\le C_m\norm{N^{m-1/2}\psi},\qquad
 \norm{N^m(T_L-T_0)\psi}\le C_m L^{-1}\norm{N^{m+2}\psi}.
\]
Expand the commutator for the first inequality and use spectral
tails for the second, which holds also at $m=0$. Differentiating
$\norm{N^m e^{isT_L}\psi}^2$ gives bounds uniform in $L$ on
compact $s$ intervals. Duhamel's formula and the second estimate
therefore give a limiting unitary group on $\cH$ preserving
$\Dinf$, differentiable there with generator $iT_0$.
Conjugating $F$ by this group and differentiating shows that
the group commutes with $F$ and its closure, hence with the
remote algebra. Differentiating again on smooth vectors and
removing the parity twist shows that $[Q_0,A]$ commutes with
each remote even smoothed operator. Applying $Q_0$ once more
gives the anticommutator assertion. Complex linearity suffices
for general even $A$.

\subsection{A uniform form of vacuum separation}\label{lift}

Consider a sequence of local forms $X_i$ in possibly changing
units. Their localization radii tend to zero. Suppose, in the
corresponding units,
\begin{equation}\label{liftcond}
 \norm{P_K X_iP_K}\le C(1+K)^b,\qquad
                  \norm{P_K X_i^\dagger\Omega}\longrightarrow0
                         \quad\text{for every fixed }K .
\end{equation}
Assume local bounded approximation of compact smears on smooth
vectors and of their adjoints on the vacuum. For point fields
this is just polar truncation of the affiliated closure. Then
$\norm{P_1X_iP_1}\to0$. We give the proof since the ordinary
separating property of the vacuum at fixed scale would not
justify this uniform assertion.

Take a Schwartz function $g$ with $\widehat g=1$ on the unit
transfer band. By (\ref{block}),
$\norm{X_i(f)P_1}\le C p_N(f)$ uniformly. Transfers from $P_1$
lie in the translated future cone $K_0=\overline V_+-2e_0$,
where $e_0$ is the unit time vector. For any $\eta>0$ the sum of
$C_c^\infty(B_\eta)$ and the Schwartz functions with Fourier
support compact and disjoint from $K_0$ is dense in Schwartz
space. In fact a distribution annihilating this sum vanishes
on the ball and has Fourier support in a translate of a one-sided
cone, up to the Fourier sign. Pair first with spatial tests in
a box in the ball. The resulting time distribution vanishes on
an interval and is a boundary value from one half-plane, hence
vanishes identically. Cutting to a compact time-frequency window
then gives a spatially analytic function vanishing in the spatial
box. Removing the window proves density.

Consequently for any $\epsilon>0$ there is an $f$ supported in
$B_\eta$, independent of $i$, with
\[
 \norm{(X_i(g)-X_i(f))P_1}<\epsilon,\qquad
 \norm{X_i(f)P_1}\le Cp_N(g)+\epsilon,\qquad
 \norm{X_i(f)^\dagger\Omega}\longrightarrow0 .
\]
For the last assertion first restrict the output to a fixed large
energy and use (\ref{liftcond}), then use the uniform tails in
(\ref{block}) for this fixed $f$. It is important that the middle
bound does not involve seminorms of $f$.

Choose a unit vector $\psi_i$ in the unit band nearly maximizing
the norm of $P_1X_i(f)P_1$. Approximate $X_i(f)$ on $\psi_i$
and its adjoint on $\Omega$ to accuracy $1/i$ by a bounded local
$A_i$ of the same parity, supported in a cone of radius $O(\eta)$
for large $i$. For fixed $\lambda>0$ the even projection
$L_i=\id_{(\lambda,\infty)}(A_iA_i^\dagger)$ satisfies
\[
 \omega(L_i)\le\lambda^{-1}\norm{A_i^\dagger\Omega}^2=o(1),
 \qquad \norm{P_1L_i}^2\le C\eta+o(1),\qquad
 \norm{(1-L_i)A_i}\le\sqrt\lambda .
\]
The middle estimate is (\ref{smallball}). Splitting the output
of $A_i$ with $L_i$ bounds the limsup of the desired norm by
$\epsilon+C\sqrt\eta(Cp_N(g)+\epsilon)+\sqrt\lambda$.
All three errors can be made arbitrarily small.

Apply this result to $X_E=E^{-5}D_I$ with Hamiltonian $H/E$.
The uniform polynomial bound follows from (\ref{strictvac}) at
low energies and the original polynomial bound at high energies.
The adjoint vacuum condition follows from the same equation since
$D_I$ is real. This gives (\ref{small}).

\subsection{A reflected test for the short-distance assumption}\label{test}

For completeness the same argument permits a useful weakening
of (\ref{OPE}). Write $R_r$ for the remainder after a sufficiently
high fixed local subtraction. Assume the crude bound
$\norm{P_KR_r P_K}\le Cr^{-N}K^N$ for $K\ge1$, which follows
for some $N$ by rescaling the separated product as in
Appendix~\ref{product} and using the coefficient bounds.
It suffices to have, for some $p>0$,
\begin{equation}\label{heat}
               \norm{e^{-\sqrt r H}R_r\Omega}=O(r^p).
\end{equation}
The square of this expression is an ordinary reflected Euclidean
correlator of the subtracted product with cluster separation
$2\sqrt r$. Thus an estimate involving only two short-distance
scales can replace a hypothesis on arbitrary external states.

In detail put $M_r(K)=\norm{P_KR_rP_K}$ and $0<\delta<p$.
Choose $b>N+4(N+\delta)$. If
$\sup_{K\ge1}M_r(K)/K^b$ were not $O(r^\delta)$, choose $T$
within a factor of two of the supremum along a violating sequence.
Then $T\le r^{-1/4}$ eventually by the crude bound. In units
$H/T$, the form $R_r^\dagger/M_r(T)$ has shrinking radius $O(rT)$,
unit compression norm, and a polynomial bound $2K^b$ for $K\ge1$.
Its adjoint vacuum norm below fixed $K$ is at most
$e^{KT\sqrt r}O(r^p)/M_r(T)=o(1)$. This contradicts
Appendix~\ref{lift}. The needed local approximation for separated
products follows by first mollifying the sites with a positive
spacelike margin. The summable tails of Appendix~\ref{product}
give convergence on smooth vectors after common time smearing,
also for adjoints. Finite sums of products of the individual
smears have affiliated closures and admit polar truncations.
Finally dyadic summation with $l>b$ gives (\ref{OPE}).

One can see the size of the Euclidean remainder required here
by writing $s=\sqrt r$, $A=A(r,w)$ and $P$ for its subtraction
through degree $D$. Put $(U,V)_s=\vev{e^{-sH}U\Omega,
e^{-sH}V\Omega}$. In $(A,A)_s$ expand both clusters to $P$.
In the two cross terms expand the remaining cluster. The leading
terms cancel in $(A-P,A-P)_s$. In particular a sufficient version
of the nested Wilson expansion is that each replacement above
has error at most
\[
 C_\epsilon r^{-2a-\epsilon}
        \left((r/s)^{D+1/2}+s^{L+1/2}\right)
\]
for fixed inner and outer truncations $D,L$, where $a$ is the
input dimension of a cluster. Each term of degree $j$ from a
replaced cluster carries the relative factor $(r/s)^j$, which
is bounded by one. Taking $D,L$ large yields (\ref{heat}).
This states explicitly the uniformity needed when the external
points in a short-distance expansion are themselves brought
together. The sign of the beta function alone does not provide
this estimate.

\section{The translation generator and the iteration}\label{charge}

\subsection{A test for the projected tensor}

We work in signature $+---$. Let $a$ be a constant translation
vector and $\theta(t)$ smooth, zero below $-1$ and one above $1$.
Define
\begin{align}
 V_\mu&=\tfrac16 x^2 a_\mu\theta(t/R),\qquad
 B_{\alpha\beta}=\partial_\alpha V_\beta-\partial_\beta V_\alpha,
 \qquad w_\beta=\partial^\alpha B_{\alpha\beta},\nonumber\\
 C_{\alpha\beta\gamma}&=\tfrac12(3\partial_\gamma B_{\alpha\beta}
       -g_{\alpha\gamma}w_\beta+g_{\beta\gamma}w_\alpha).
                                                        \label{testtensor}
\end{align}
Here $B,C,w$ are test tensors local to this calculation.
The reason for the choice of the quadratic polynomial is that
in the future of the step $B_{\alpha\beta}=(x_\alpha a_\beta-
x_\beta a_\alpha)/3$, $w=a$ and $C=0$. In the past all three
vanish. Thus $C$ has compact time support and is a function of
$x/R$ with no extra power of $R$. Directly, $\Pi C=C$ since
$dB=0$ and the metric terms cancel the trace. Also
\begin{equation}\label{divergence}
 \partial^\alpha C_{\alpha\beta\gamma}=\partial_\gamma w_\beta,
 \qquad
 \partial^\gamma C_{\alpha\beta\gamma}
       =\square B_{\alpha\beta}
       =\partial_\alpha w_\beta-\partial_\beta w_\alpha .
\end{equation}

Let $\chi_R=\chi(\mathbf x/R)$ equal one for $|\mathbf x|\le2R$
and vanish for $|\mathbf x|\ge3R$. Set
\begin{equation}
           L_R(a)=-\int d^4x\,\chi_R C^{\alpha\beta\gamma}
                                      D_{\alpha\beta\gamma}.
\end{equation}
Consider its commutator with a fixed local field near the origin.
On integrating by parts, derivatives of $\chi_R$ multiplying $C$
are spacelike to the field for large $R$. The current term becomes,
up to a constant,
\[
          \int\chi_R\,dw\wedge dJ=-\int d\chi_R\wedge dw\wedge J .
\]
The last expression has zero commutator by locality, since $dw$
has compact time support. This is why we kept the dual curl
in (\ref{hook}). The stress term is $\int\chi_R(\partial^\gamma
w^\beta)T_{\beta\gamma}$. Replace $w$ here by $a\theta(t/R)$.
The difference of the two vector functions has compact time
support and drops out by conservation and locality. What remains
is the ordinary stress tensor charge with a time profile of
integral one. This proves (\ref{ward}), up to a choice of overall
sign for translations, also for every fixed product of local
smears when $R$ is large enough.

\subsection{Why a positive energy interval is empty}

Fix a small energy $e$. To compare successive cutoffs we normalize
all matrix elements by the same power of $e$, so that $b_n$ below
equals $(E_n/e)^5 b(E_n)$ in the notation of
Section~\ref{conclusion}. Put
\[
 E_n=\frac{e}{2}(1+2^{-n}),\qquad h_n=E_n-E_{n+1},\qquad
 R_n=L\,2^{2n}/e,\qquad b_n=\frac{B(E_n)}{e^5},\qquad L\ge4 .
\]
In the commutator of $L_{R_n}$ with $D_I$ between states below
$E_{n+1}$, the intermediate energies below $E_n$ give at most
$C R_n^4 B(E_n)^2$. Above $E_n$ the smeared insertion necessarily
transfers energy at least $h_n$. For any $N$, the inverse Fourier
$L^1$ cost of its test restricted smoothly to such transfers is
bounded by
\begin{equation}
                C_N R_n^4(R_n h_n)^{-N}.
\end{equation}
Indeed in dilated coordinates the test is fixed and smooth, and
the transfer cutoff removes frequencies below $R_n h_n/2$.
The bound follows by integrating the Schwartz tails with finitely
many derivatives. Use $B(2e)^2$ up to $2e$ and on the intervals
$[2^\ell e,2^{\ell+1}e]$, $\ell\ge1$, replace $h_n$ by
$2^{\ell-1}e$ and $B(2e)$ by $B(2^{\ell+1}e)$.
We have $B(2^{\ell+1}e)\le Ce^5 2^{m(\ell+1)}$ for some
$m\ge5$, uniformly in small $e$. One can first smear $D_I$ by
a compact approximate identity of unit $L^1$ norm. These same
bounds justify the point limit by summable tails.

Taking $N>2m$ and using (\ref{interpolation}) now gives
\begin{align}
 \frac{G(E_{n+1})}{e^6}
     &\le C L^4 2^{8n} b_n^2+C_N L^{4-N}2^{(8-N)n},\nonumber\\
 b_{n+1}
     &\le C L^{12/5}2^{24n/5} b_n^{6/5}
             + C_N L^{(12-3N)/5}2^{(24-3N)n/5}.               \label{iterate}
\end{align}
To see explicitly that the increasing constants do no harm,
take $N>\max(55,2m)$ and use the induction bound
\[
                  b_n\le c_0 L^{-12}2^{-25n}.
\]
The first term of (\ref{iterate}) is then bounded by
$C c_0^{6/5}L^{-12}2^{-126n/5}$. Choose $c_0$ small enough
that this is at most half the bound for $b_{n+1}$. Next choose
$L$ large enough for the second term. Only now choose $e>0$
small enough for the initial inequality, using (\ref{small}).
The limit is (\ref{zero}). For the last step of
Section~\ref{conclusion}, the same Fourier estimate with fixed
transfer $e/2-d>0$ and the polynomial energy bounds proves
$\norm{L_R P_d}+\norm{L_R^\dagger P_d}\to0$. This completes
the argument.

\clearpage
\phantomsection
\pdfbookmark[1]{References}{references}

\end{document}